\documentclass[12pt]{article}
\usepackage{float}
\usepackage{authblk}
\usepackage{amssymb,amsmath}
\usepackage{graphicx}
\usepackage{caption} 
\usepackage{subcaption}
\usepackage{cite}
\usepackage{xcolor}
\usepackage{setspace}
\usepackage{appendix}
\usepackage{makecell}
\usepackage{array}
\usepackage{tabularx}
\newcolumntype{M}[1]{>{\centering\arraybackslash}m{#1}}
\usepackage[colorlinks=true,urlcolor=blue,citecolor=blue,linkcolor=red,linktocpage=true,pdfproducer=medialab]{hyperref}
\usepackage[a4paper,width=17cm,height=25cm]{geometry}
\usepackage{morefloats}
\usepackage{siunitx}
\makeatletter 
\renewcommand{\@dotsep}{10000} 
\makeatother
\allowdisplaybreaks[4]

\renewcommand{\arraystretch}{1.2}
\begin{document}
\title{Investigating the semileptonic $B_{s}\to D^{(\ast)}_{s}\tau\nu_{\tau}$ decays in the model independent scenarios and leptoquark models.}
\author[1,2]{Zhuo-Ran Huang\thanks{\texttt huangzhuoran@126.com}}
\author[3]{M.Ali Paracha\thanks{\texttt aliparacha@sns.nust.edu.pk }} 
\author[3]{Faisal Munir Bhutta\thanks{\texttt faisal.munir@sns.nust.edu.pk }}
 \affil[1]{\it Department of Physics, College of Physics, Mechanical and Electrical Engineering, Jishou University, Jishou 416000, China}
 \affil[2]{School of Physics, Sun Yat-Sen University, Guangzhou 510275, China}
\affil[3]{\it School of Natural Sciences (SNS), National University of Sciences and Technology (NUST), Sector H-12, Islamabad, Pakistan}
\maketitle
\begin{abstract}
We investigate possible new-physics (NP) effects in $B_s\to D_s^{(\ast)}\tau\bar{\nu}_\tau$ decays. The hadronic form factors for the $B_s\to D_s^{(\ast)}$ transitions, recently calculated using continuum Schwinger
function methods, provide the theoretical input for our predictions. We perform global fits to the NP Wilson coefficients using available experimental data, considering both model-independent scenarios and the leptoquark models. We then use the fitted parameters to predict the lepton flavor universality ratios
$R_{D_s^{(\ast)}}$, the forward-backward asymmetries, the
$\tau$-polarization asymmetries, and the longitudinal
polarization fraction of the $D_s^\ast$ meson. For the single-operator, the $V_1$, $V_2$, and $S_2$ scenarios are compatible with the data at the 95\% confidence
level. The model-independent $S_1$ scenario is marginal, while the tensor scenario is excluded at this level. The leptoquark models provide acceptable fits. The predicted $q^2$ distributions show differences among the scenarios, particularly in the LFU ratios and polarization and forward-backward asymmetries. These differences will be helpful to discriminate the three different LQ models from each other.
\end{abstract}
\newpage
\section{Introduction}
Signatures of new physics (NP) beyond the Standard Model (SM) can be investigated via both direct and indirect searches. Direct searches look for new particles produced at high-energy colliders, while indirect searches look for departure from SM predictions through precision measurements. For indirect searches, the observables associated with flavor physics plays a pertinent role to test NP. In flavor physics, semileptonic decays of $B$ mesons plays a useful role not only to test NP, but also the precision tests of the SM.

Over the past decade, the tension between the SM predictions and experimental measurements of the branching-fraction ratios $R_{D^{(\ast)}}$\cite{Huang:2018nnq,Huang:2025kof,Kapoor:2024ufg,Cheung:2020sbq,Huang:2021fuc} has been a subject of debate among flavor physics community. It may  hint the possible violation of lepton flavor universality (LFU) and has motivated the possible NP explanation. The LFU violation was first observed by BABAR collaboration\cite{BaBar:2012obs}. Later on it was confirmed by the other B factories including BABAR\cite{BaBar:2013mob}, Belle\cite{Belle:2015qfa,Belle:2016ure,Belle:2016dyj,Belle:2017ilt,Belle:2019rba}, most recent one is LHC-b\cite{LHCb:2023zxo,LHCb:2023uiv,LHCb:2024jll} and Belle-II\cite{Belle-II:2024ami,Belle-II:2025yjp}. The recent update average values of $R_{D^{(\ast)}}$ measured by above mentioned experiments are given by Heavy Flavor Averaging Group (HFLAV). The measured experimental average values of $R(D)|_{\text{exp}}=0.358\pm 0.024$ and $R_{(D^{\ast})}|_{\text{exp}}=0.281\pm 0.011$\cite{HFLAV:2022esi}. These averages show deviation from the SM prediction by $2.5\sigma$ and $2.3\sigma$\cite{FermilabLattice:2015ilb,Na:2015kha,Fajfer:2012vx}. In addition to $R_{D^{(\ast)}}$ anomaly, there are other hints of NP in flavor changing charged current $b\to c\tau\nu$ has been observed. In particular the ratio of branching fractions $R_{J/\psi}=\frac{\mathcal{B}(B_{c}\to J/\psi\tau\nu)}{\mathcal{B}(B_{c}\to J/\psi\mu\nu)}$\cite{Huang:2018nnq,Tang:2022nqm} has been measured by CMS and LHCb at CERN\cite{CMS:2025jfx,LHCb:2017vlu}. The combined result of CMS and LHCb shows a deviation of $1.9\sigma$ from the SM prediction\cite{Harrison:2020nrv}. As pointed out in \cite{Colangelo:2016ymy}, the flavor anomaly can be connected between the inclusive and exclusive determination of the Cabibo Kobayashi and Maskawa (CKM) matrix element $V_{cb}$. Hence as a complementary test, it is natural to probe NP through other channels which follows the $b\to c\ell\nu$ quark level transition. These channels can be tested in current and future high energy physics colliders.

The measurement of CKM matrix element $|V_{cb}|$ with $B_{s}\to D^{(\ast)}_{s}\mu\nu$ decays measured by LHCb collaboration\cite{LHCb:2020cyw} motivates researchers to investigate NP through semileptonic $B_{s}\to D^{(\ast)}_{s}\ell\nu$ decays whose quark level transition is $b\to c\ell\nu$. There were several studies being done recently on $B_{s}\to D^{(\ast)}_{s}\mu\nu$ both in the framework of the SM as well as beyond\cite{Hu:2026ecj,Ivanov:2026pul,Harrison:2023dzh,Penalva:2023snz,Yadav:2024zrn}.

In this work, we analyze the  possible NP effects in $B_s\to D_s^{(\ast)}\ell\bar{\nu}_\ell$ decays within model-independent framework and LQ models\cite{Li:2016vvp}. The LQ models which we consider in this work are $R_{2}$, $S_{1}$ and $U_{1}$. We consider both observables that test lepton flavor universality (LFU),
such as the ratios $R_{D_s^{(\ast)}}$, and lepton-flavor-dependent observables (LFD), including the $\tau$-polarization asymmetries, the longitudinal polarization fraction, and the forward-backward asymmetries. We describe the NP contributions using a low-energy effective field theory, in which short-distance effects are
encapsulated in Wilson coefficients multiplying four-fermion operators. In the model independent scenarios, the various Dirac structure of four fermion operators plays a role in effective Hamiltonian. Some of these structures might appear in differnt NP scenarios such as the right handed contribution appears in the left right symmetric models\cite{Pati:1974yy,Mohapatra:1974hk,Mohapatra:1974gc}. Furthermore, the scalar contribution arises in a model with extra charged scalar particles\cite{Kalinowski:1990ba,Hou:1992sy,Crivellin:2013wna}, while tensor operators originates after Fierz-rearrangement on scalar operators\cite{Fedele:2023ewe}.

In our analysis, we first update the constraints on the NP
Wilson coefficients and then use their best-fit values to
predict the physical observables in $B_s\to D_s^{(\ast)}\ell\bar{\nu}_\ell$ decays. The hadronic form factors required for these predictions were recently
calculated using continuum Schwinger function methods (CSMs)\cite{Hu:2026ecj}.

In Sec.\ref{TH}, we introduce the theoretical framework for the $B_s\to D_s^{(\ast)}\ell\bar{\nu}_\ell$ decays. In Sec.\ref{Ffactor}, we express the hadronic matrix elements in terms of transition form factors and discuss their calculation using continuum Schwinger function methods (CSMs). In Sec.\ref{WC1}, we obtain constraints on the Wilson coefficients from available experimental data. In Sec.\ref{PA}, we present the phenomenological analysis of the physical observables. Finally, Sec.\ref{Conc} summarizes our conclusions.
\section{Theoretical Framework for $B_{s}\to D^{(\ast)}_{s}\ell\nu_{\ell}$ Decays}\label{TH}
In this section we present the theoretical framework for $B_{s}\to D^{(\ast)}_{s}\ell\nu_{\ell}$ decays within an effective field theory (EFT). At quark level the decay is governed by the $b\to c\ell\nu_{\ell}$ transition. In the EFT approach, the effective Hamiltonian in the SM and beyond can be written as,
\begin{equation}
   \mathcal{H}_{\text{eff}} =\frac{4G_{F}}{\sqrt{2}} V_{cb}\left[ (1 + C_{V_1})O_{V_1} + C_{V_2}O_{V_2} + C_{S_1}O_{S_1} + C_{S_2}O_{S_2} + C_TO_T \right] + \text{h.c.} \,,
      \label{eq:lag}
\end{equation}
where $G_{F}$ is the Fermi coupling constant, $C_{X}(X=V_{1},V_{2},S_{1},S_{2},T)$ represents the NP coefficients and $O_{X}$ are four fermion operators with different Lorentz and chiral  structure. The  operators $O_{X}$ given in Eq.(\ref{eq:lag}) with left and right handed chiralities can explicitly be written as,
\begin{eqnarray}
 &O_{S_1} =  (\bar{c}_L b_R)(\bar{\tau}_R \nu_{L}) \,, \,\,\,
    O_{S_2} =  (\bar{c}_R b_L)(\bar{\tau}_R \nu_{L}) \,, \nonumber \\
  &  O_{V_1} = (\bar{c}_L \gamma^\mu b_L)(\bar{\tau}_L \gamma_\mu \nu_{L}) \,,  \,\,\,
     O_{V_2} = (\bar{c}_R \gamma^\mu b_R)(\bar{\tau}_L \gamma_\mu \nu_{L}) \,, \nonumber \\
  & O_T =  (\bar{c}_R \sigma^{\mu\nu} b_L)(\bar{\tau}_R \sigma_{\mu\nu} \nu_{L}) \,.
   \label{eq:operators}
\end{eqnarray}
as\cite{Tanaka:2012nw,Sakaki:2014sea}
\begin{equation}
 \begin{split}
  H^{\lambda_{M}}_{V_{1,2,\lambda}}(q^{2})=&\varepsilon^{\ast}_{\mu}(\lambda)\langle M(\lambda_{M})|\bar c\gamma^{\mu}(1\mp\gamma_{5})b|B\rangle \, ,\\
   H^{\lambda_{M}}_{S_{1,2,\lambda}}(q^{2})=&\langle M(\lambda_{M})|\bar c(1\pm\gamma_{5})b|B\rangle \, ,\\
    H^{\lambda_{M}}_{T,\lambda\lambda^{\prime}}(q^{2})=-& H^{\lambda_{M}}_{T,\lambda^{\prime}\lambda}(q^{2})= \varepsilon^{\ast}_{\mu}(\lambda)\varepsilon^{\ast}_{\nu}(\lambda^{\prime})\langle M(\lambda_{M})|\bar c\sigma^{\mu\nu}(1-\gamma_{5})b|B\rangle \, ,
 \end{split}
\label{eq:Helicity}
\end{equation}
where $\lambda_{M}$ and $\lambda$ represent the final state vector $D^{\ast}$ meson and exchange particle helicities. The amplitudes given in Eq.(\ref{eq:Helicity}) can be expressed in terms of transition form factors and can be used to analyze the above mentioned physical observables. In next section we will briefly discuss the form factors of $B_s\to D_s^{(\ast)}$ used to investigate the structure of NP.
\section{$B_{s}\to D^{(\ast)}_{s}$ Transition Form Factors}\label{Ffactor}
The hadronic matrix elements for the $B_s\to D_s^{(\ast)}$ transitions are parameterized in terms of Lorentz-invariant form factors. These form factors depend on the squared momentum transfer $q^2=(p-k)^2$, where $p$ and $k$ are the
four-momenta of the initial and final mesons, respectively.
The matrix elements can be written as,
\begin{align}
\label{eq:Fp0_parametrization}
 \langle D_{s}(k)|\bar c\gamma_\mu b|B_s(p)\rangle & = \left[(p+k)_\mu-{m_{B_s}^2-m_{D_{s}}^2 \over q^2}q_\mu\right] F_1(q^2)+q_\mu{m_{B_s}^2-m_{D_s}^2 \over q^2}F_0(q^2) \,,\\
  \langle D^{\ast}_s(k) | \bar c \gamma^\mu b | B_s(p) \rangle
  & = -{2i V(q^2) \over m_{B_s} + m_{D^{\ast}_{s}} }\, \varepsilon^{\mu\nu\rho\sigma}\, \epsilon_\nu^*\, {p}_\rho\, {k}_\sigma\,, \\
  \langle D^{\ast}_{s}(k) | \bar c \gamma^\mu\gamma^5 b | B_s(p) \rangle
  & = 2m_{D^{\ast}_{s}} A_0(q^2) { \epsilon^* \cdot q \over q^2 } q^\mu + (m_{B_s} + m_{D^{\ast}_{s}}) A_1(q^2) \left[ \epsilon^{*\mu} - { \epsilon^* \cdot q \over q^2 } q^\mu \right] \notag \\
  &~~~ - A_2(q^2) { \epsilon^* \cdot q \over m_{B_s} + m_{D^{\ast}_{s}} } \left[ p^{\mu} + k^{\mu} - { m_{B_s}^2 - m_{D^{\ast}_{s}}^2 \over q^2 } q^\mu \right] \,,
\end{align}
The form factors given in Eq.(\ref{eq:Fp0_parametrization}) in the whole kinematical range of $q^{2}$ can be parametrized as\cite{Hu:2026ecj},
\begin{eqnarray}
F(q^{2})=\alpha_{1}+\alpha_{2}q^{2}+\frac{\alpha_{3}(q^{2})^{2}}{m^{2}-q^{2}}\label{FF}
\end{eqnarray}
and were recently computed in the framework of CSMS\cite{Hu:2026ecj} to analyze the observables in the SM as well as in NP. The numerical values of the form factors are evaluate using  Schlessinger point method (SPM), whose numerical values are presented in Table.\ref{tab:BsDs-form-factors}.
\begin{table}[!htbp]
\centering
\caption{Schlessinger point method interpolation parameters
for the form factors of the $B_s\to D_s$ and
$B_s\to D_s^\ast$ transitions
\cite{Hu:2026ecj}.}
\label{tab:BsDs-form-factors}
\begin{tabular}{c c c c c}
\hline\hline
Transition & Form factor $F$ & $\alpha_1^f$
& $\alpha_2^f\;[\mathrm{GeV}^{-2}]$
& $\alpha_3^f\;[\mathrm{GeV}^{-2}]$ \\
\hline
$B_s\to D_s$      & $F_1$ & $0.672(16)$ & $0.0317(15)$ & $0.0463(28)$ \\
$B_s\to D_s$      & $F_0$ & $0.672(17)$ & $0.0106(14)$ & $0.0184(24)$ \\
\hline
$B_s\to D_s^\ast$ & $A_0$ & $0.632(16)$ & $0.0263(18)$ & $0.0433(12)$ \\
$B_s\to D_s^\ast$ & $A_1$ & $0.597(13)$ & $0.0141(15)$ & $0.0262(10)$ \\
$B_s\to D_s^\ast$ & $A_2$ & $0.552(27)$ & $0.0213(14)$ & $0.0505(16)$ \\
$B_s\to D_s^\ast$ & $V$   & $0.740(12)$ & $0.0416(14)$ & $0.0657(12)$ \\
\hline\hline
\end{tabular}
\end{table}

The form factors associated with tensor operators are defined as,
\begin{align}
\langle D_{s}(k)|\bar{c}\sigma_{\mu\nu} b|B_s(p)\rangle & = -i ( p_\mu k_\nu - k_\mu p_\nu ) { 2F_T(q^2) \over m_{B_s}+m_{D_s} } \,,\\
 \langle D_s(k) |\bar c \sigma^{\mu\nu} q_\nu b| B_s(p) \rangle
  & = -2T_1(q^2)\, \varepsilon^{\mu\nu\rho\sigma}  \epsilon_\nu^*\, {p}_{\rho}\, {k}_{\sigma}\,, \\[0.5em]
  \langle D_s(k) |\bar c \sigma^{\mu\nu}\gamma_5 q_\nu b| B_s(p) \rangle
  & = - T_2(q^2) \Big[(m_{B_s}^2-m_{D_s^{\ast}}^2) \epsilon^{*\mu} - (\epsilon^* \cdot q) (p + k)^\mu\Big] \notag \\
  &~~~ - T_3(q^2) (\epsilon^* \cdot q) \left[q^\mu-{q^2 \over m_{B_s}^2-m_{D^{\ast}_s}^2} (p + k)^\mu \right] \,,
\end{align}
since the tensor form factors $T(q^{2})$ for $B_{s}\to D^{(\ast)}_{s}$ decays are not evaluated  in the CSMS framework, hence  can be related to the vector $V(q^2)$ and axial vector $A(q^2)$ form factors  through the quark level equations of motion \cite{Ivanov:2016qtw,Azatov:2018knx}:
\begin{align}
 F_T(q^2) & = -\frac{ \big(m_b+m_c\big)}{q^2}(m_{B_s}+m_{D_s})\big(F_0(q^2)-F_1(q^2)\big) \,, \\
 T_1(q^2) & = {m_b+m_c \over m_{B_s} + m_{D^{\ast}_s}} V(q^2) \,, \\
 T_2(q^2) & = {m_b-m_c \over m_{B_s} - m_{D^{\ast}_s}} A_1(q^2) \,, \\
 T_3(q^2) & = -{m_b-m_c \over q^2 } \Big[ m_{B_s} \big( A_1(q^2)-A_2(q^2) \big) + m_{D^{\ast}_{s}} \big(A_2(q^2)+A_1(q^2)-2A_0(q^2)\big) \Big] \,,
\end{align}
where the quark masses are evaluated at $\overline{\mathrm{MS}}$  renormalization scheme at $\mu=\overline{m_b}$.
\section{Constraints on the Wilson coefficients.}\label{WC1}
In this section, we present constraints on the Wilson coefficients in model-independent scenarios and leptoquark (LQ) models. Among the ten LQ models that provide ultraviolet (UV) completions for SM fermions with left-handed neutrinos
\cite{Dorsner:2016wpm,Buchmuller:1986zs,Angelescu:2018tyl}, in this work we consider three models that can explain the
$b\to c\tau\nu$ anomalies. In the following subsections we present the constraints on the Wilson coefficients constraints in Model independent scenarios as well in the LQ models.
\subsection{Wilson coefficients constraints in Model Independent Scenarios.}
In this section, we present the experimental constraints on the Wilson coefficients associated with individual NP operators in the effective Hamiltonian given in Eq.(\ref{eq:lag}). The NP Wilson coefficients can be determined through a global fit analysis without assuming any specific NP model at particular high energy scale. The fit minimizes the following $\chi^{2}$ function as,
\begin{equation}
\chi^2 (C_X) = \sum_{m,n=1}^{\text{data}} \left( O^{th}(C_X) - O^{exp} \right)_m
\left( V^{exp} + V^{th} \right)^{-1}_{mn}
\left( O^{th}(C_X) - O^{exp} \right)_n.
\end{equation}\label{chi}
where in Eq.(\ref{chi}), $O^{th}$ and $ O^{exp}$ represents the theoretical predictions and experimental measurements respectively, while $ V^{exp}$ and $V^{th}$ are their corresponding covariance matrices. To obtain the best fit values of the Wilson coefficients we use the theoretical predictions and experimental values of the observables $R_{D^{(\ast)}}$, $P_{\tau}(D^{\ast})$,$R_{J/\psi}$, $F^{D^{\ast}}_{L}$ and $R_{\Lambda_{c}}$. The experimental measurements of these observables, reported by BaBar, Belle, Belle II, CMS and LHCb, are presented in Table~\ref{tab:exdata}.The theoretical predictions used in the fit are accommodated by a covariance matrix $V^{\text{th}}$, which accounts for uncertainties in the form factors and their correlations. For the said observables in the SM, the value of $\chi^{2}_{\text{SM}}=50.019$. Furthermore, in this work a goodness of fit for given NP scenarios is expressed by the "Pull" value. For the Wilson coefficients best fit values, the pull with respect to the SM is given as\cite{Iguro:2024hyk}.
\begin{eqnarray}
\text{Pull}=\sqrt{\chi^{2}_{SM}-\chi^{2}_{NP}}(\sigma).\label{pulldef}
\end{eqnarray}

\begin{figure}[!t]
\begin{center}
\includegraphics[scale=0.22]{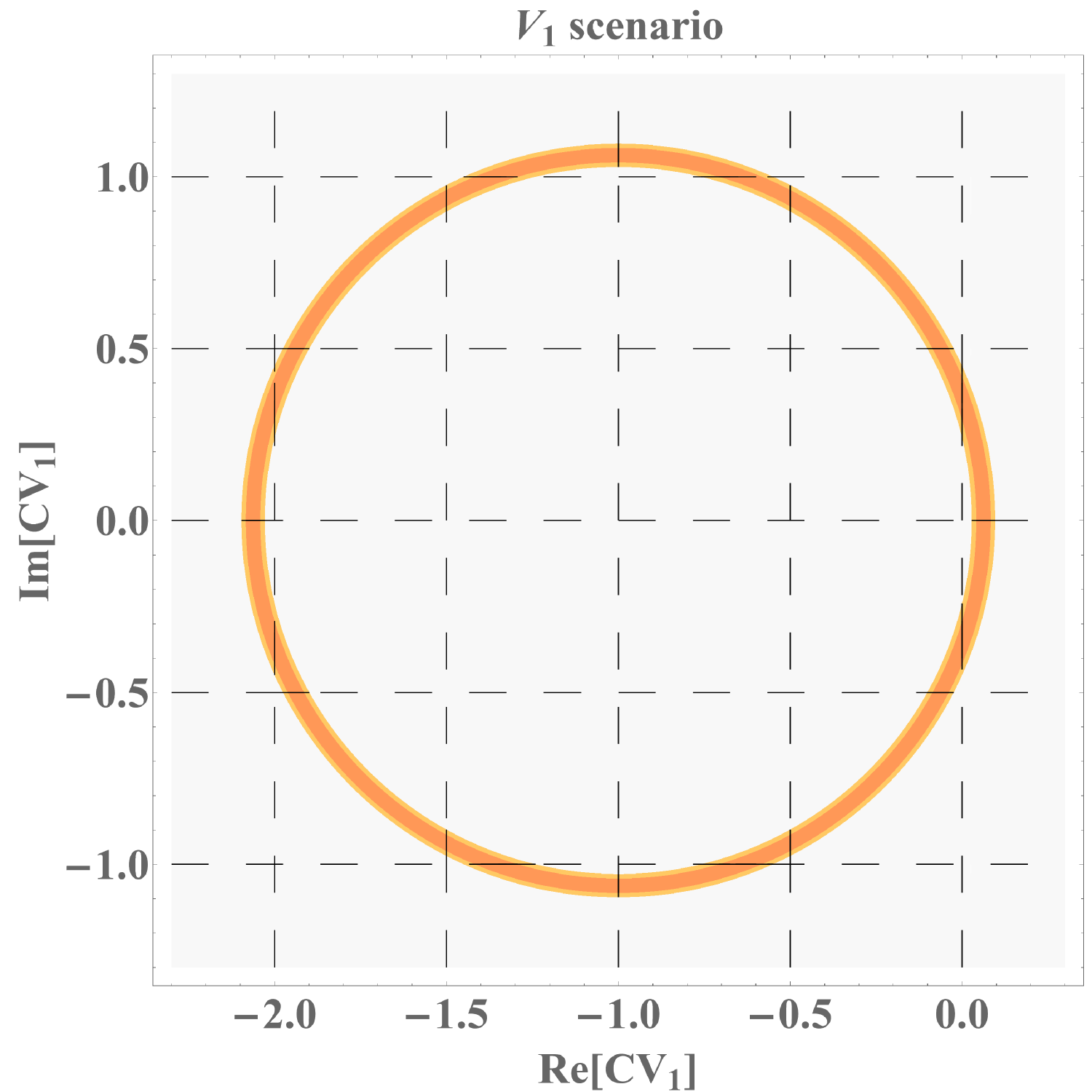}
\includegraphics[scale=0.22]{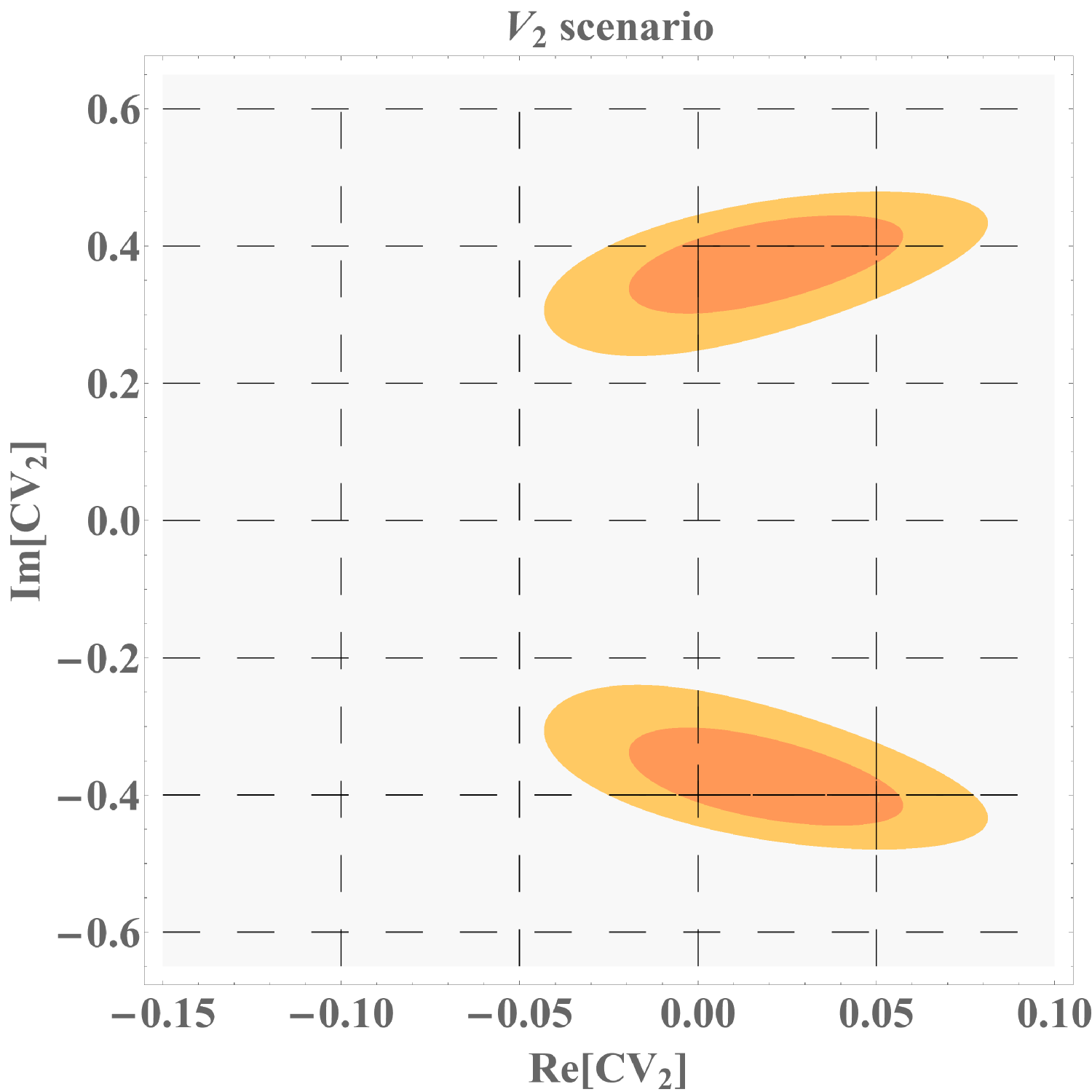}
\includegraphics[scale=0.22]{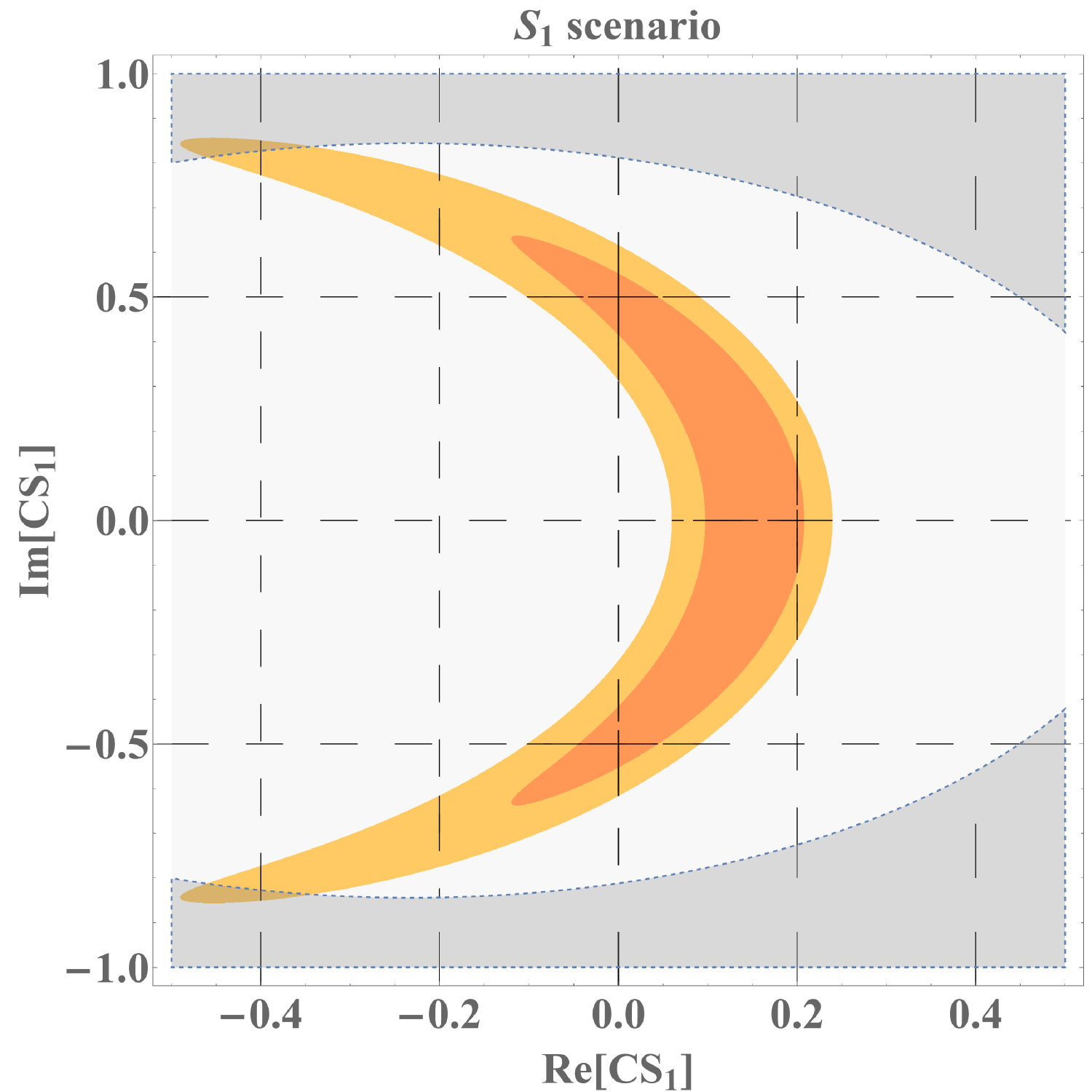}
\includegraphics[scale=0.22]{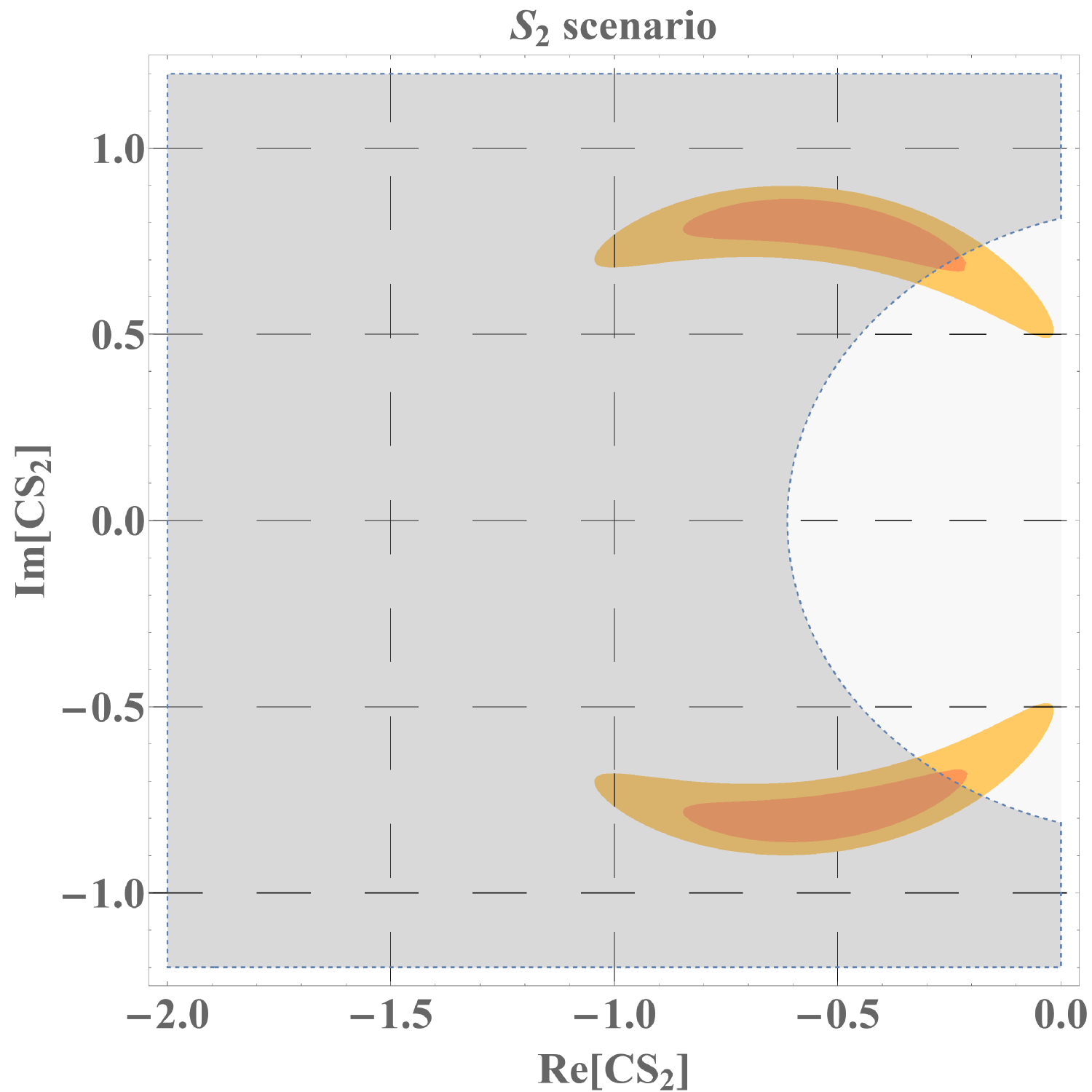}
\includegraphics[scale=0.22]{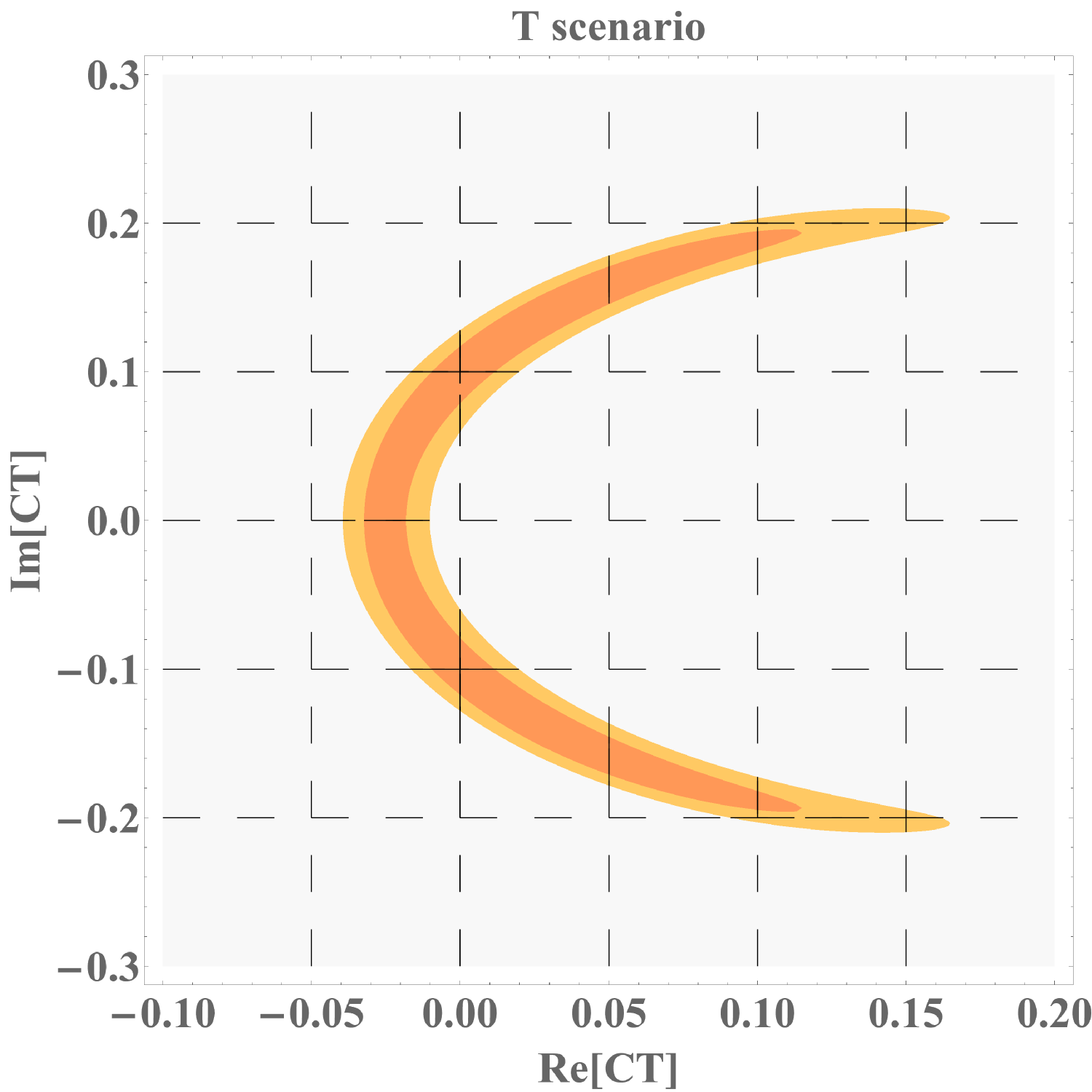}
\caption{
Constraints on the Wilson coefficients by the $b\to c\tau\nu$ data at  $1\sigma$ and $2\sigma$, and the limit on $\mathcal B(B_c \to \tau\nu)$. The forbidden regions by $\mathcal B(B_c \to \tau\nu)<30\%$ are in dark gray.}
\label{fig:constraint2}
\end{center}
\end{figure}

The fitted values of the Wilson coefficients in the model independent scenarios without and with implementing $\mathcal{B}(B_{c}\to\tau\nu)<30\%$ along with pull and $p$-values are presented in Table.\ref{tab:wcoef1a} and Table.\ref{tab:wcoef1}. It is important to mention that for single operator scenarios, the global fit analysis is being performed using 23 degree of freedom corresponding $\chi^{2}_{\text{crit}}\approx 35.17$ at $95\%$ confidence level (CL). The scenario $S_{1}$ shows that marginal compatibility with experimental data. The $V_1$, $V_2$, and $S_2$ scenarios remain allowed, whereas the tensor scenario T is excluded at $95\%$  CL, with $\chi^2_{\min}=36.08$. In addition to the numerical results, Fig.\ref{fig:constraint2} shows the regions of the Wilson coefficients allowed by the $b\to c\tau\nu$ data at $1\sigma$ and $2\sigma$, together with the regions excluded by the constraint $\mathcal{B}(B_c\to\tau\nu)<30\%$.
\begin{table*}[!htbp]\small%
\centering
\caption{Experimental data used in the fits.}
\begin{tabular}{c c c c c }
\hline
\hline
    & $R_D$ & $R_{D^*}$& Correlation & $P_\tau(D^*)$\\
\hline
BaBar \cite{Lees:2012xj,Lees:2013uzd}       &$0.440(58)(42)$    &$0.332(24)(18)$   &$-0.27$  &$-$\\
Belle \cite{Huschle:2015rga}       &$0.375(64)(26)$    &$0.293(38)(15)$   &$-0.49$ &$-$ \\
Belle \cite{Hirose:2016wfn}       &$-$    &$0.270(35)(_{-0.025}^{+0.028})$   &$0.33$ &$-0.38(51)(_{-0.16}^{+0.21})$ \\
LHCb  \cite{Aaij:2017uff,Aaij:2017deq,LHCb:2023uiv}       &$-$    &$0.267(12)(19)$   &$-$ &$-$\\
Belle \cite{Abdesselam:2019dgh}   &$0.307(37)(16)$    &$0.283(18)(14)$   &$-0.54$ &$-$\\
LHCb  \cite{Aaij:2015yra,LHCb:2023zxo}                            & $0.441(60)(66)$ & $0.281(18)(24)$& -0.43 & $-$\\
LHCb \cite{Chen:2024hln} &  $0.249(43)(47)$    &  $0.402(81)(85)$ & $-0.39$ & $-$\\
Belle II \cite{Belle-II:2025yjp}&  $0.418(74)(51)$    &  $0.306(34)(18)$ & $-0.22$ & $-$\\
Belle II \cite{Belle-II-1}&   $0.439(55)(46)$   &  $0.242(19)(16)$ & $-0.20$ & $-$\\
Belle II\cite{Warburton:2026dbt}       &$-$    &$0.222(41)(30)$   &$0.25$ &$-0.33(115)(65)$ \\
\hline
\hline
\end{tabular}
\centering
\begin{tabular}{c c c c}
\hline
\hline
     &$R_{J/\psi}$ & $F_L^{D^{*}}$ & $R_{\Lambda_c}$\\
\hline
LHCb \cite{Aaij:2017tyk}       &$0.71(17)(18)$ & $-$ & $-$\\
Belle \cite{Adamczyk:2019wyt,Abdesselam:2019wbt}& $-$& $0.60(8)(4)$ & $-$\\
LHCb \cite{LHCb:2022piu} & $-$ & $-$ & $0.242(26)(40)(59)$ \\
LHCb \cite{LHCb:2023ssl} & $-$ & $0.43(6)(3)$ & $-$\\
CMS  \cite{CMS:2025jfx}             &  $0.49(11)(24)$   &  $-$            &   $-$  \\
LHCb \cite{LHCb-2}       &$0.51(12)(8)$ & $-$ & $-$\\
\hline
\hline
\end{tabular}
\label{tab:exdata}
\end{table*}
\begin{table*}[!b]  
\centering  
\renewcommand{\arraystretch}{1.2}  
\setlength{\tabcolsep}{6pt}  
\scriptsize  
\caption{Best-fit values of the Wilson coefficients in different NP scenarios without $\mathcal B(B_c\to\tau\nu)<30\%$.} 
\begin{tabular}{c c c c c c}  
\hline\hline  
\textbf{NP Scenario} & \textbf{Best-fit Value} & \textbf{$\chi^2/dof$} & \textbf{Corr.} & \textbf{p-value (\%)} & \textbf{Pull ($\sigma$)} \\  
\hline  
$V_1$  & $(1+{\rm Re}[C_{V_1}])^2 + ({\rm Im}[C_{V_1}])^2 = 1.130(29)$  
       & $30.58/23$  & --  & $13.3$  & $4.40$ \\  
\hline  
$V_2$  & ${\rm Re}[C_{V_2}], {\rm Im}[C_{V_2}] = (0.019(25), \pm 0.381(46))$  
       & $30.01/23$  & $\pm 0.55$  & $14.9$  & $4.47$ \\  
\hline  
$S_1$  & ${\rm Re}[C_{S_1}], {\rm Im}[C_{S_1}] = (0.154(37), 0.000(474))$  
       & $35.13/23$  & $0$  & $5.04$  & $3.85$ \\  
\hline  
$S_2$  & ${\rm Re}[C_{S_2}], {\rm Im}[C_{S_2}] = (-0.527(210), \pm 0.799(51))$  
       & $29.98/23$  & $\mp 0.06$  & $14.9$  & $4.47$ \\  
\hline  
$T$  & ${\rm Re}[C_T], {\rm Im}[C_T] = (0.033(54), \pm 0.144(55))$  
       & $36.08/23$  & $\pm 0.99$  & $4.04$  & $3.73$ \\  
\hline\hline  
\end{tabular}  
\label{tab:wcoef1a}  
\end{table*}  

\begin{table*}[!htbp]  
\centering  
\renewcommand{\arraystretch}{1.2}  
\setlength{\tabcolsep}{6pt}  
\scriptsize  
\caption{Best-fit values of the Wilson coefficients in different NP scenarios, with $\mathcal B(B_c\to\tau\nu)<0.3$.} 
\begin{tabular}{c c c c c c}  
\hline\hline  
\textbf{NP Scenario} & \textbf{Best-fit value} & \textbf{$\chi^2/dof$} & \textbf{Corr.} & \textbf{p-value ($\%$)} & \textbf{pull ($\sigma$)} \\  
\hline  
$V_1$  & $(1+{\rm Re}[C_{V_1}])^2 + ({\rm Im}[C_{V_1}])^2 = 1.130(29)$  
& $30.58/23$  & --  & $13.3$  & $4.40$ \\  
\hline  
$V_2$  & ${\rm Re}[C_{V_2}], {\rm Im}[C_{V_2}] = (0.019(25), \pm 0.381(46))$  
& $30.01/23$  & $\pm 0.55$  & $14.9$  & $4.47$ \\  
\hline  
$S_1$  & ${\rm Re}[C_{S_1}], {\rm Im}[C_{S_1}] = (0.154(37), 0.000(474))$  
& $35.13/23$  & $0$  & $5.04$  & $3.85$ \\ 
\hline  
$S_2$  & ${\rm Re}[C_{S_2}], {\rm Im}[C_{S_2}] = (-0.249(271), \pm 0.694(163))$  
& $31.79/23$  & $\mp 0.96$  & $10.45$  & $4.26$ \\  
\hline  
$T$  & ${\rm Re}[C_T], {\rm Im}[C_T] = (0.033(54), \pm 0.144(55))$  
& $36.08/23$  & $\pm 0.99$  & $4.04$  & $3.73$ \\    
\hline\hline  
\end{tabular}  
\label{tab:wcoef1}  
\end{table*}
\subsection{Constraints on Wilson coefficients in Leptoquark Models.}
\begin{figure}[!t]
\begin{center}
\includegraphics[scale=0.22]{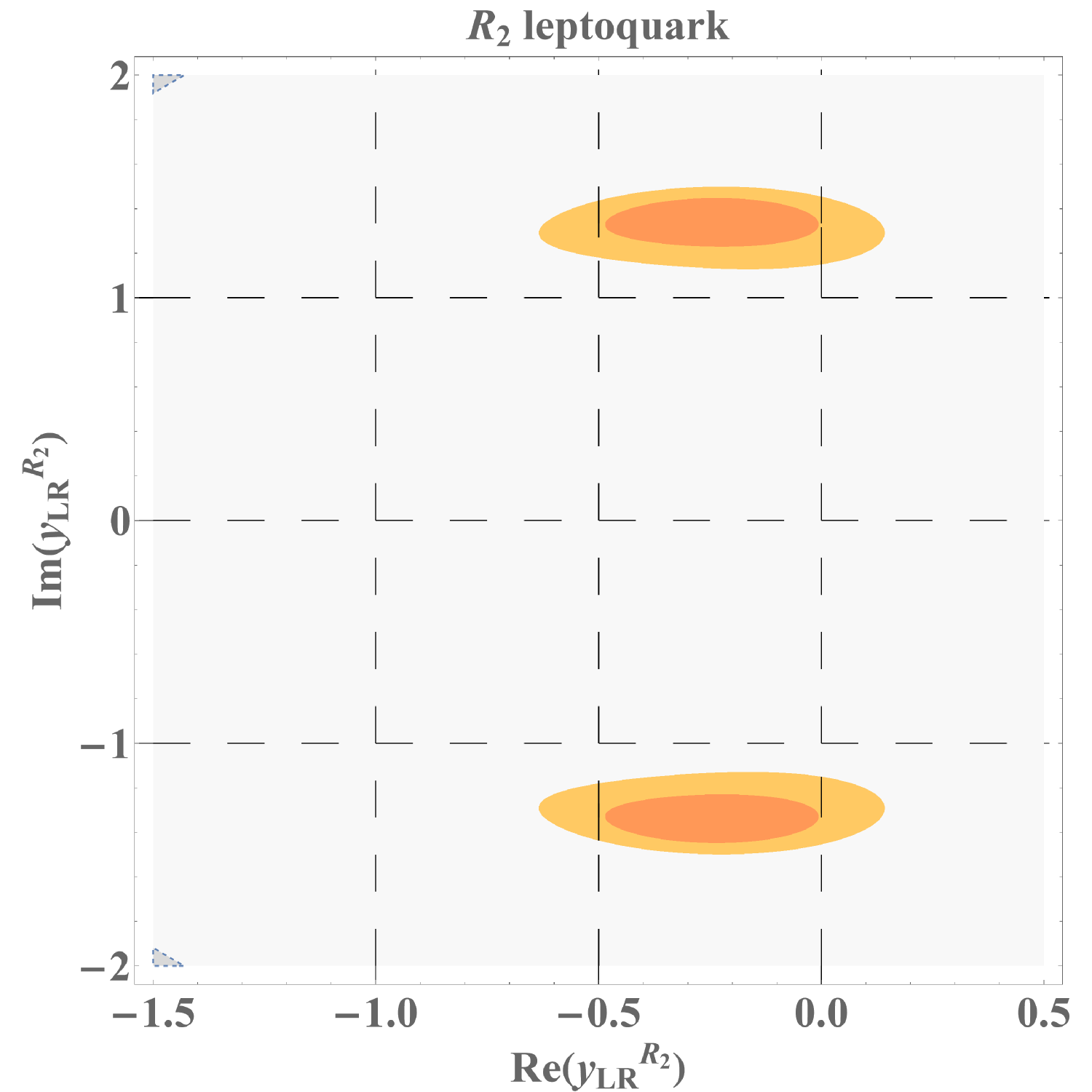}
\includegraphics[scale=0.22]{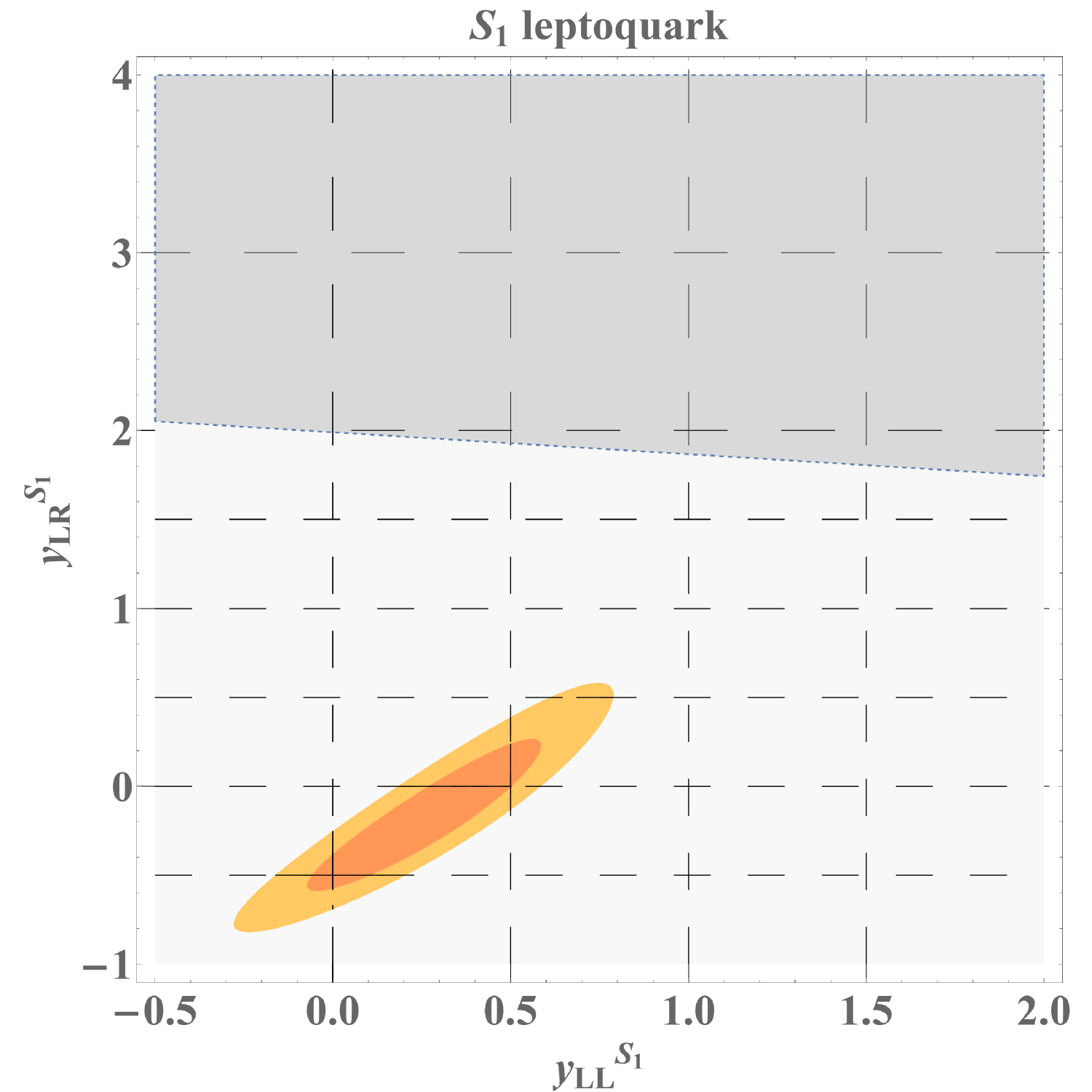}
\includegraphics[scale=0.22]{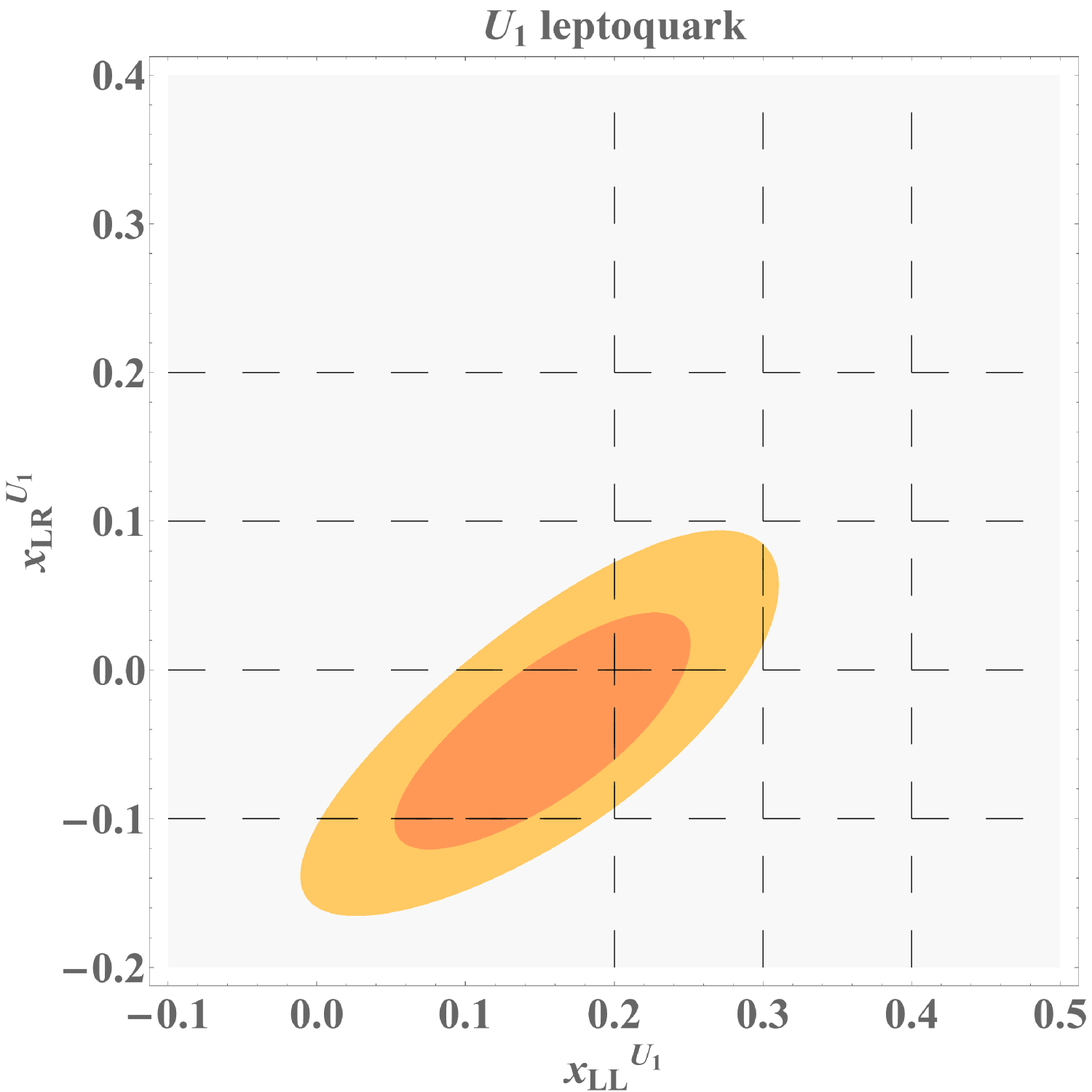}
\caption{Constraints on the leptoquark couplings from the $b\to c\tau\nu_{\tau}$ data at $1\sigma$ and $2\sigma$, with and without $\mathcal{B}(B_{c}\to\tau\nu_{\tau})$.}
\label{fig:constraintLQ}
\end{center}
\end{figure}

In this section, we present the experimental constraints on the
Wilson coefficients in the leptoquark (LQ) models considered
in this work. We focus on the $R_2$, $S_1$, and $U_1$ models,
which have been shown to provide possible explanations for
the $b\to c\tau\nu$ anomalies in Refs.~\cite{Sakaki:2013bfa,Dorsner:2016wpm,Angelescu:2018tyl,Iguro:2018vqb}.The quantum numbers of these LQ models are presented in Table~\ref{tab:lq}.
\begin{table}[!htbp]\small%
\centering
\caption{Quantum numbers and couplings of the leptoquarks which can explain the $b\rightarrow c\tau\nu$ anomalies. Here $F\equiv3B+L$.}
\begin{tabular}{ccccc}
\hline
\hline
&\begin{tabular}{c}SM quantum number\\$[\textrm{SU}(3)\times\textrm{SU}(2)\times\textrm{U}(1)]$\end{tabular}&$F$&Spin&Fermions coupled to\\
\hline
$R_2$&$(3,2,7/6)$&$0$&$0$&$\bar{c}_R\nu_L,\bar{b}_L\tau_R$\\
$S_1$&$(\bar{3},1,1/3)$&$-2$&$0$&$\bar{b}_L^c\nu_L,\bar{c}_L^c\tau_L,\bar{c}_R^c\tau_R$\\
$U_1$&$(3,1,2/3)$&$0$&$1$&$\bar{c}_L\gamma_{\mu}\nu_L,\bar{b}_L\gamma_{\mu}\tau_L,\bar{b}_R\gamma_{\mu}\tau_R$\\
\hline
\hline
\end{tabular}
\label{tab:lq}
\end{table}
For the said LQ models, the global $\chi^{2}$ best fit values of the NP couplings with and without implementing the constraint $\mathcal{B}(B_{c}\to\tau\nu_{\tau})<30\%$ along with the p-values and pulls are given in Table.\ref{tab:wcoef3}. Additionally, we have also plotted the values of Wilson coefficients, within the ranges of $1\sigma$ and $2\sigma$, which are depicted in Fig.\ref{fig:constraintLQ}.
\begin{table*}[!htbp]  
\centering  
\renewcommand{\arraystretch}{1.2}  
\setlength{\tabcolsep}{6pt}  
\scriptsize  
\caption{Best-fit values of the NP couplings in the leptoquark models with and without $\mathcal B(B_c\to\tau\nu)<0.3$.} 
\begin{tabular}{c c c c c c}  
\hline\hline  
\textbf{LQ Type} & \textbf{Best-fit values}  (with and without $\mathcal B(B_c\to\tau\nu)<0.3$) & \textbf{$\chi^2/dof$} & \textbf{Corr.} & \textbf{p-value (\%)} & \textbf{Pull ($\sigma$)} \\  
\hline  
$R_2$  & ${\rm Re}[y_L^{c\tau}(y_R^{b\tau})^*], {\rm Im}[y_L^{c\tau}(y_R^{b\tau})^*] = (-0.246(158), \pm 1.352(70))$  
       & $29.16/23$  & $\pm 0.01$  & $17.5$ & $4.56$ \\  
\hline  
$S_1$  & ${y_L^{b\tau}(Vy_L^*)^{c\tau}, y_L^{b\tau}(y_R^{c\tau})^*} = (0.259(217),-0.185(280))$  
       & $30.16/23$  & $0.92$  & $14.4$  & $4.45$ \\  
$S_1$  & ${y_L^{b\tau}(Vy_L^*)^{c\tau}, y_L^{b\tau}(y_R^{c\tau})^*} = (-12.547(217), 0.185(280))$  
       & $30.16/23$  & $0.92$  & $14.4$  & $4.45$ \\  
\hline  
$U_1$  & ${(Vx_L)^{c\tau}(x_L^{b\tau})^*, (Vx_L)^{c\tau}(x_R^{b\tau})^*} = (0.153(66), -0.044(52))$  
       & $29.90/23$  & $0.76$  & $15.2$  & $4.48$ \\  
$U_1$  & ${(Vx_L)^{c\tau}(x_L^{b\tau})^*, (Vx_L)^{c\tau}(x_R^{b\tau})^*} = (-6.297(66), 0.044(52))$  
       & $29.90/23$  & $0.76$  & $15.2$  & $4.48$ \\  
\hline\hline  
\end{tabular}  
\label{tab:wcoef3}  
\end{table*}
\section{Phenomenological Analysis of Physical Observables }\label{PA}
In this section, we present a phenomenological analysis of the
physical observables associated with the semileptonic decays
$B_s\to D_s^{(\ast)}\ell\bar{\nu}_\ell$ in
model-independent scenarios and leptoquark models. The observables
considered in this analysis include the lepton flavor universality
(LFU) ratio $R_{D_s^{(\ast)}}$, the longitudinal $\tau$
polarization asymmetry $P_\tau(D_s^{(\ast)})$, the longitudinal
polarization fraction $F_L^{D_s^\ast}$ of the final-state
$D_s^\ast$ meson, and the forward-backward asymmetry
$A^{\mathrm{FB}}_{D_s^\ast}$.

The differential LFU ratio is defined as
\begin{equation}
R_{D_s^{(\ast)}}(q^2)=
\frac{
\displaystyle \frac{d\Gamma(B_s\to D_s^{(\ast)}
\tau\bar{\nu}_\tau)}{dq^2}
}{
\displaystyle \frac{d\Gamma(B_s\to D_s^{(\ast)}
\ell\bar{\nu}_\ell)}{dq^2}
},
\label{eq:RDs}
\end{equation}
where $\ell=e,\mu$ and $q^2$ is the invariant mass squared
of the lepton-neutrino pair.
The differential forward-backward asymmetry for
$B_s\to D_s^{(\ast)}\tau\bar{\nu}_\tau$ is given by
\begin{equation}
A^{\mathrm{FB}}_{D_s^{(\ast)}}(q^2)=
\frac{
\displaystyle
\int_0^1 \frac{d^2\Gamma}{dq^2\,d\cos\theta}\,
d\cos\theta
-
\int_{-1}^0 \frac{d^2\Gamma}{dq^2\,d\cos\theta}\,
d\cos\theta
}{
\displaystyle
\int_{-1}^1 \frac{d^2\Gamma}{dq^2\,d\cos\theta}\,
d\cos\theta
},
\label{eq:AFB}
\end{equation}
where $\theta$ is the angle between the $\tau$ momentum and
the direction opposite to the $D_s^{(\ast)}$ momentum in
the $\tau\bar{\nu}_\tau$ rest frame.
The longitudinal $\tau$ polarization asymmetry in
$B_s\to D_s^{(\ast)}\tau\bar{\nu}_\tau$ is given by
\begin{equation}
P_\tau(D_s^{(\ast)};q^2)=
\frac{
\displaystyle \frac{d\Gamma_{\lambda_\tau=1/2}}{dq^2}
-
\displaystyle \frac{d\Gamma_{\lambda_\tau=-1/2}}{dq^2}
}{
\displaystyle \frac{d\Gamma_{\lambda_\tau=1/2}}{dq^2}
+
\displaystyle \frac{d\Gamma_{\lambda_\tau=-1/2}}{dq^2}
},
\label{eq:Ptau}
\end{equation}
where $\lambda_\tau=\pm 1/2$ denotes the helicity of the
$\tau$ lepton.

The longitudinal polarization fraction of the final-state
$D_s^\ast$ meson in
$B_s\to D_s^\ast\tau\bar{\nu}_\tau$ is defined as
\begin{equation}
F_L^{D_s^\ast}(q^2)=
\frac{
\displaystyle \frac{d\Gamma_{\lambda=0}}{dq^2}
}{
\displaystyle
\frac{d\Gamma_{\lambda=0}}{dq^2}
+\frac{d\Gamma_{\lambda=+1}}{dq^2}
+\frac{d\Gamma_{\lambda=-1}}{dq^2}
},
\label{eq:FLDs}
\end{equation}
where $\lambda_{D_s^\ast}=0,\pm 1$ denotes the helicity
of the $D_s^\ast$ meson.
\subsection{Predictions for the Physical Observables in a Model Independent Scenario}
In this subsection, we present the predictions for the above mentioned  physical observables using the best-fit Wilson coefficients given in Tables~\ref{tab:wcoef1a}
and~\ref{tab:wcoef1}. The numerical results for the SM and the model-independent scenarios are summarized in Tables~\ref{tab:obser1} and~\ref{tab:obser12}. The  
uncertainties arises from the hadronic form factors and the Wilson coefficients.

\begin{figure}[!htbp]
\begin{tabular}{ccc}
\includegraphics[scale=0.45]{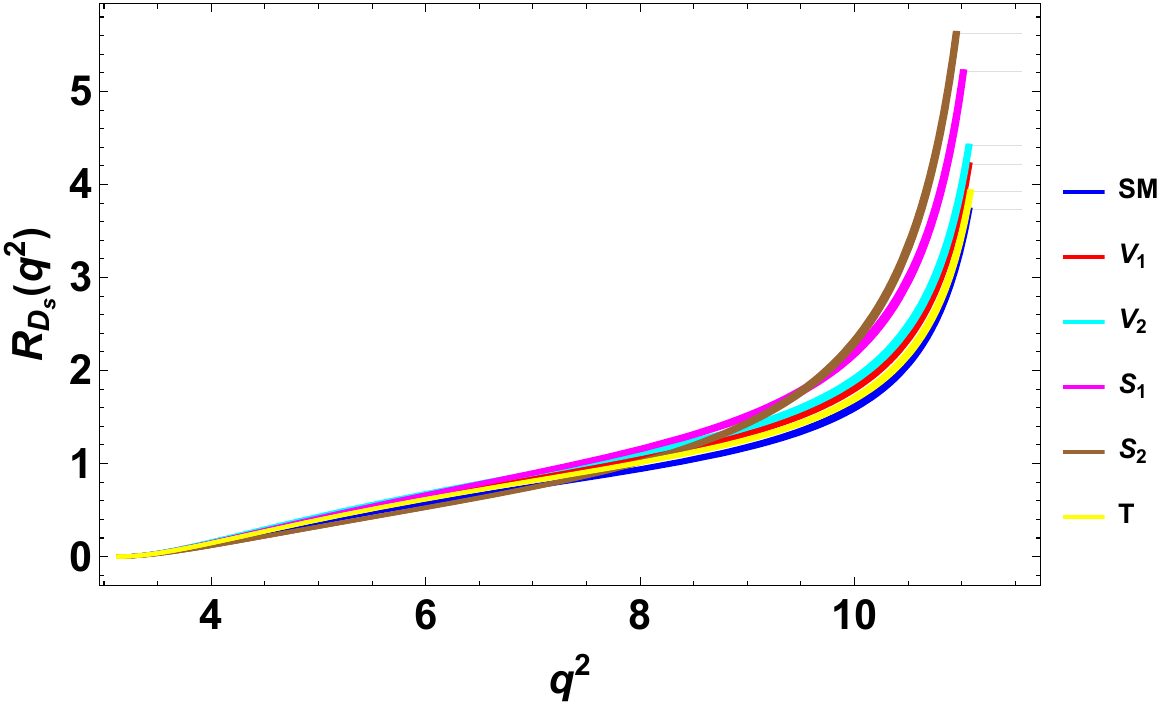}&
\includegraphics[scale=0.45]{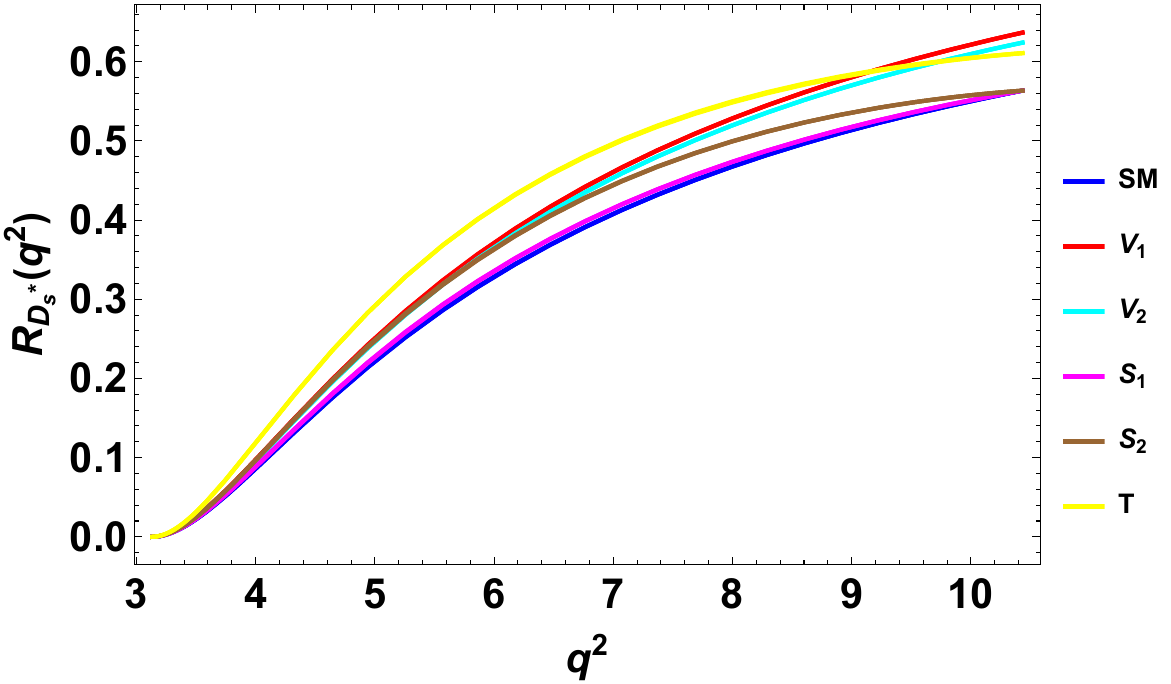}&
\end{tabular}
\caption{Predictions for the differential ratios $R_{D_{s}}(q^2)$ (left) and $R_{D^*_{s}}(q^2)$(right) in the SM and in Model independent scenarios $V_{1},V_{2},S_{1},S_{2}$ and $T$.}
\label{fig:RDs}
\end{figure}

\begin{figure}[!htbp]
\begin{tabular}{ccc}
\includegraphics[scale=0.45]{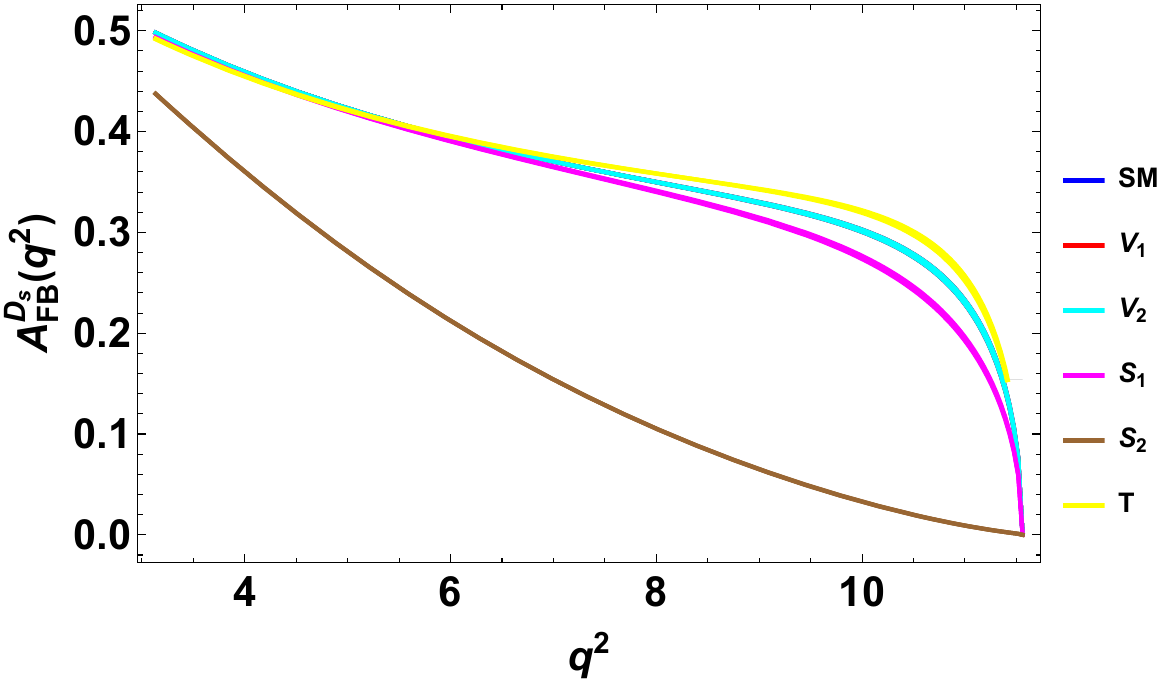}&
\includegraphics[scale=0.45]{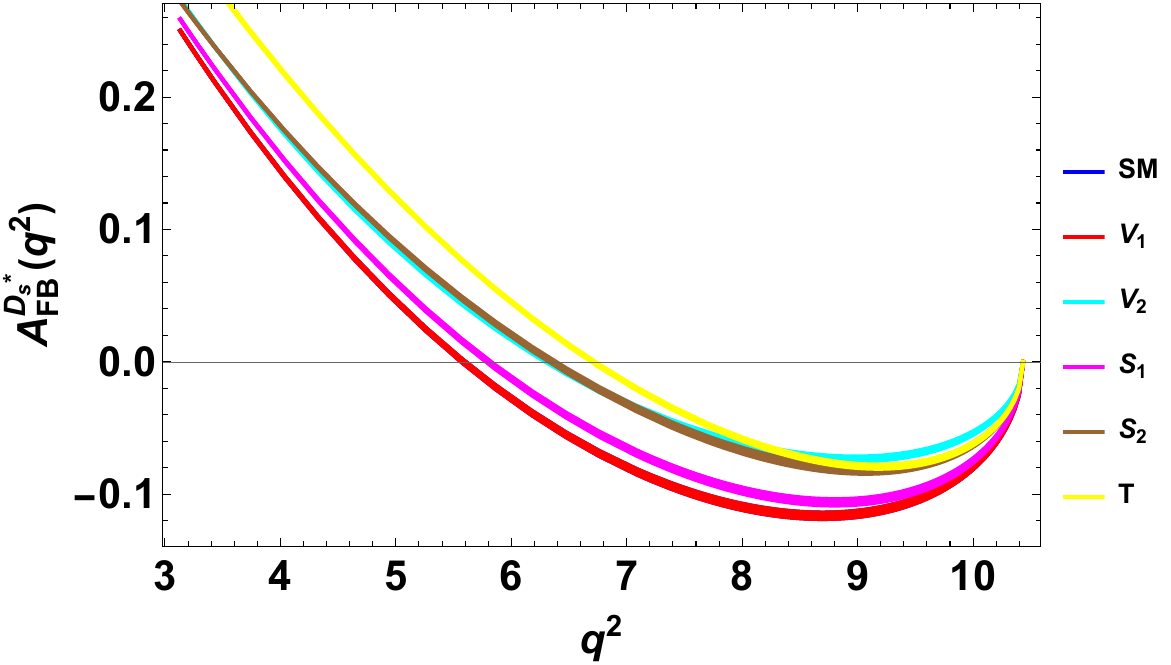}&
\end{tabular}
\caption{Predictions for the forward backward asymmetry  $A^{D_{s}}_{\text{FB}}(q^2)$ (left) and  $A^{D^{\ast}_{s}}_{\text{FB}}(q^2)$ (right) in the SM and in Model independent scenarios $V_{1},V_{2},S_{1},S_{2}$ and $T$.}
\label{fig:AFB}
\end{figure}

\begin{figure}[!htbp]
\begin{tabular}{ccc}
\includegraphics[scale=0.45]{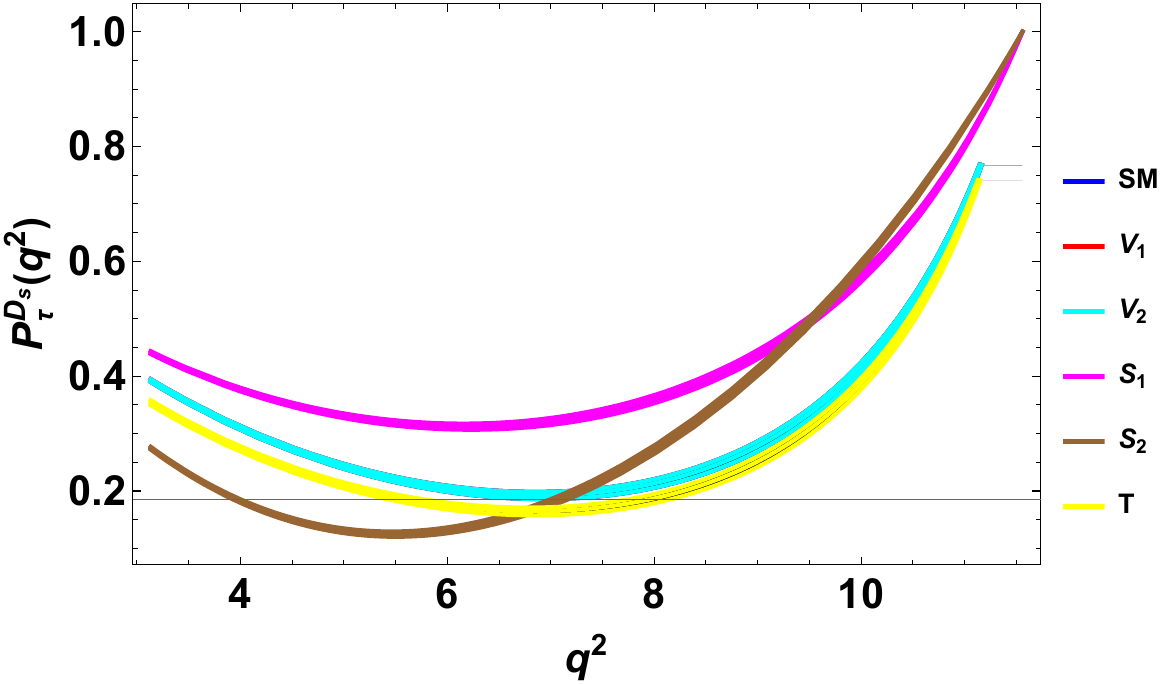}&
\includegraphics[scale=0.45]{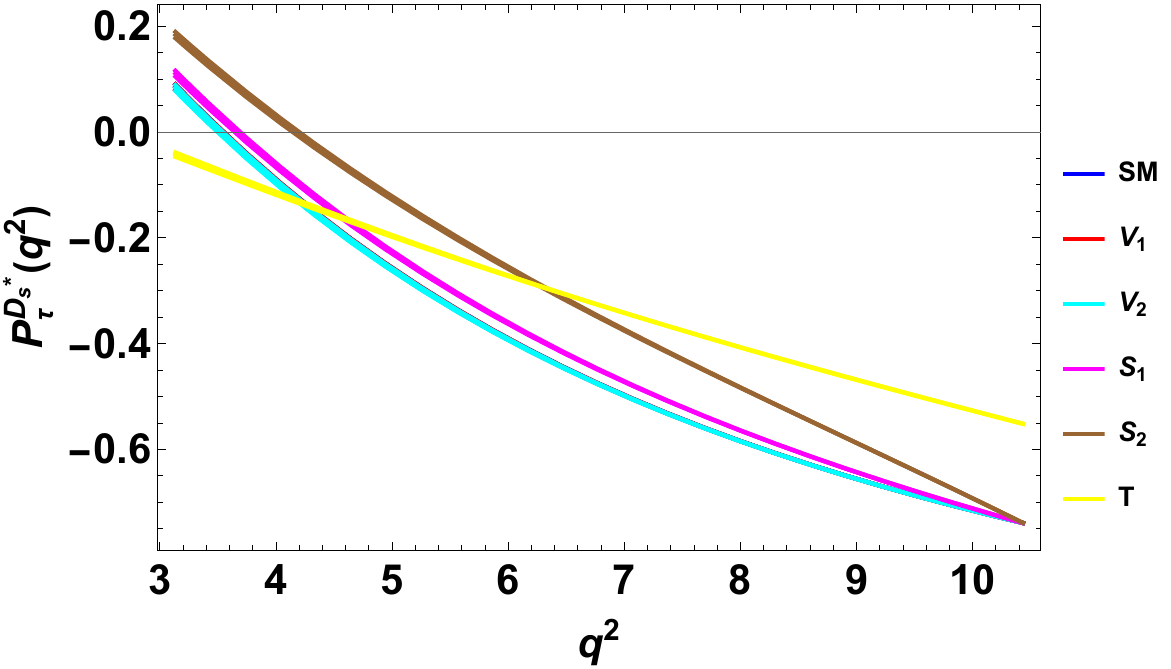}&
\end{tabular}
\caption{Predictions for the differential polarizations $P_\tau^{D_{s}^{(*)}}(q^2)$ in the SM and in Model independent scenarios $V_{1},V_{2},S_{1},S_{2}$ and $T$.}
\label{fig:LPADs}
\end{figure}

\begin{figure}[!htbp]
\centering
\includegraphics[width=0.6\linewidth]{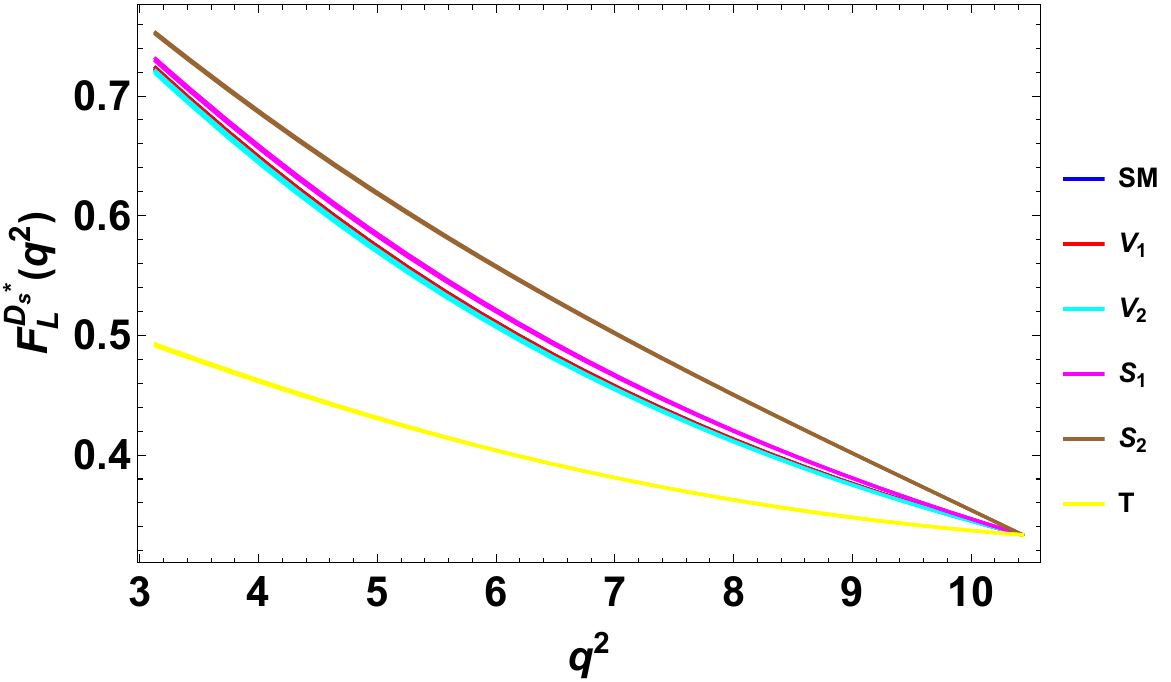}
\caption{Predictions for the longitudinal polarization fraction
$F_L^{D_s^\ast}(q^2)$ of the final-state $D_s^\ast$ meson
in the SM and the model-independent scenarios
$V_1$, $V_2$, $S_1$, $S_2$, and $T$.}
\label{fig:FDst}
\end{figure}

To further investigate the effects of NP contributions, we also study the $q^2$ dependence of the differential LFU ratios, longitudinal $\tau$ polarization asymmetries, longitudinal polarization fraction of the $D_s^\ast$ meson, and forward-backward asymmetries. The corresponding predictions are depicted  in Figs.\ref{fig:RDs}-\ref{fig:FDst}.
\begin{table*}[!b]\small%
\centering
\caption{Predictions for $R_{D_s}$, $R_{D_s^*}$, $P_\tau(D_s)$ and $P_\tau(D_s^*)$ in the model-independent scenarios. The first and second errors come from the hadronic form factors and the Wilson coefficients.}
\begin{tabular}{ccccc}
\hline
\hline
Scenario & $R_{D_s}$& $R_{D_s^*}$   &$P_\tau(D_s)$ & $P_\tau(D_s^*)$ \\
\hline
SM             &$0.292(9)(0)$ & $0.247(4)(0)$ &$0.262(25)(0)$ &$-0.515(8)(0)$ \\
$V_1$       &$0.330(11)(9)$ & $0.279(5)(8)$ &$0.262(25)(0)$ &$-0.515(8)(0)$ \\
$V_2$       &$0.345(11)(22)$ & $0.274(5)(10)$ &$0.262(25)(0)$ &$-0.516(8)(0)$ \\
$S_1$      & $0.357(13)(83)$ &  $0.251(4)(2)$ &$0.397(23)(79)$
&$-0.493(9)(14)$   \\
$S_2$      & $0.332(12)(35)$ &  $0.256(4)(9)$ &$0.351(24)(56)$
&$-0.459(11)(50)$   \\
$T$       &$0.312(6)(28)$ & $0.297(5)(41)$ &$0.232(28)(42)$ &$-0.360(6)(92)$ \\
\hline
\hline
\end{tabular}
\label{tab:obser1}
\end{table*}

\begin{table*}[!htbp]\small%
\centering
\caption{Predictions for $F_L^{D_s^*}$, $\mathcal{A}^{\text{FB}}_{D_s}$ and $\mathcal{A}^{\text{FB}}_{D_s^{\ast}}$ in the model-independent scenarios. The first and second errors come from the hadronic form factors and the Wilson coefficients.}
\begin{tabular}{cccc}
\hline
\hline
Scenario  &$F_L^{D_s^*}$ &$\mathcal{A}^{\text{FB}}_{D_s}$& $\mathcal{A}^{\text{FB}}_{D_s^{\ast}}$\\
\hline
SM          &$0.447(4)(0)$ & $0.363(1)(0)$ & $-0.064(4)(0)$\\
$V_1$       &$0.447(4)(0)$ & $0.363(1)(0)$ & $-0.064(4)(0)$\\
$V_2$        &$0.445(4)(2)$ & $0.363(1)(0)$ & $-0.021(4)(9)$\\
$S_1$     &$0.455(4)(5)$  & $0.348(3)(43)$   & $-0.052(4)(3)$ \\
$S_2$     &$0.467(4)(18)$  & $0.228(2)(83)$   & $-0.044(4)(21)$ \\
$T$      &$0.379(4)(41)$ & $0.370(1)(20)$ & $-0.005(3)(27)$\\
\hline
\hline
\end{tabular}
\label{tab:obser12}
\end{table*}

 Figure.\ref{fig:RDs} shows the predictions for $R_{D_s}(q^2)$ and $R_{D_s^\ast}(q^2)$
in the SM and the $V_1$, $V_2$, $S_1$, $S_2$, and $T$ scenarios. Both differential LFU ratios increase with $q^2$ in all the scenarios. For $R_{D_s}(q^2)$, both $S_{1}$ and $S_{2}$ exhibit a pronounced enhancement relative to the SM at high $q^2$. In contrast, for $R_{D_s^\ast}(q^2)$, the tensor scenario $T$ shows a comparatively larger enhancement in the kinematical region  $q^2\simeq 5$--$7\,\mathrm{GeV}^2$.

Figure.\ref{fig:AFB} depicts the corresponding forward-backward
asymmetries $A^{\text{FB}}_{D_s}(q^2)$ and $A^{\text{FB}}_{D_s^\ast}(q^2)$. The asymmetry for the $D_s$ final state decreases with increasing $q^2$, with a strong suppression in the scalar $S_2$ scenario. or the $D_s^\ast$ final state, the forward-backward asymmetry changes sign from positive to negative at $q^2\simeq 5.5$--$6.3\,\mathrm{GeV}^2$, with the
zero-crossing point depending on the scenario under consideration. These differences in the $q^2$ dependence may help distinguish the effects of different NP operators.

Figure.\ref{fig:LPADs} shows the $q^2$ dependence of the longitudinal
$\tau$ polarization asymmetries $P_\tau^{D_s}(q^2)$ and
$P_\tau^{D_s^\ast}(q^2)$ in the SM and the NP scenarios under consideration.

For the $D_s$ final state meson, the polarization asymmetry
decreases initially with increasing $q^2$ and then subsequently increases 
towards the upper limit of the kinematic range. The $S_1$
scenario exhibits a comparatively large polarization
asymmetry at intermediate $q^2$, reaching a minimum of
approximately $0.3$ near $q^2\simeq 6\,\mathrm{GeV}^2$.
The $S_2$ scenario shows a deeper minimum of approximately
$0.1$--$0.15$ near $q^2\simeq 5$--$6\,\mathrm{GeV}^2$.
Both $S_{1}$ and $S_{2}$ scenarios exhibit a noticeable rise in
polarization at high $q^2$, and  their values converges at the upper limit of kinematic range.

For the $D_s^\ast$ final state meson, the polarization asymmetry
decreases with increasing $q^2$ in all the NP scenarios. The $S_2$ scenario generates a comparatively
larger positive $\tau$ polarization at low $q^2$ and start becoming negative at approximately $q^2\simeq 4.5\,\mathrm{GeV}^2$.
The NP tensor scenario $T$ exhibits a less negative $\tau$ polarization at high $q^2$ than the other scenarios, with the difference becoming more prominent  for $q^2\gtrsim 6\,\mathrm{GeV}^2$. These features proposed  that measurements of the $q^2$ dependence of the $\tau$ polarization asymmetry could help to distinguish the contributions of different NP operators.

Figure.\ref{fig:FDst} demonstrates the $q^2$ dependence of the longitudinal helicity fraction $F_L^{D_s^\ast}(q^2)$ of the final-state $D_s^\ast$ meson in the SM and the $V_1$, $V_2$, $S_1$, $S_2$, and $T$ scenarios. The $F_L^{D_s^\ast}(q^2)$  decreases with increasing $q^2$ in all the scenarios considered.

The $S_2$ scenario shows the maximum deviation relative to the SM at low $q^2$, with $F_L^{D_s^\ast}(q^2)$ reaching approximately $0.75$ near $q^2\simeq  3\,\mathrm{GeV}^2$. In contrast, the tensor scenario $T$ also predicts a deviation towards the lower side of SM, with the polarization fraction being approximately $0.49$ in the same region. The $V_1$, $V_2$, and $S_1$ scenarios remain relatively close to the SM prediction.

The differences among the scenarios gradually decrease with increasing $q^2$, and all the predictions converge to approximately $0.33$ near the upper limit of the kinematical range. The low-$q^2$ region therefore provide a  greater sensitivity to the contributions of the $S_2$ and $T$ operators.
\subsection{Predictions for Physical Observables in Leptoquark Models}
In this subsection, we present the predictions for the  physical observables under consideration in the $R_2$, $S_1$,
and $U_1$ leptoquark models. Using the best-fit leptoquark couplings, we compute the numerical values of these observables, which are summarized in  Tables~\ref{tab:obserLQ1} and~\ref{tab:obserLQ2}. The first and second uncertainties arise from the hadronic form factors and the leptoquark couplings, respectively.

To further analyze the effects of leptoquark contributions, we also study the $q^2$ dependence of the differential LFU ratios, longitudinal $\tau$ polarization asymmetries, longitudinal polarization fraction of the $D_s^\ast$ meson, and forward-backward asymmetries. The corresponding predictions are presented in the following figures.

Figure.\ref{fig:RDsLQ} depitcs the $q^2$ dependence of the differential LFU ratios $R_{D_s}(q^2)$ and $R_{D_s^\ast}(q^2)$ in the SM and the $R_2$, $S_1$, and $U_1$ leptoquark models. Both  $R_{D_s}(q^2)$ and $R_{D_s^\ast}(q^2)$ increase with $q^2$ in all the models considered. For $R_{D_s}(q^2)$, the predictions remain relatively close to the SM  at low and intermediate $q^2$. However, the departure from the SM is pronounced at high $q^2$. The $U_1$ model exhibits the
largest enhancement relative to the SM near the upper limit of the kinematic range, followed by the $S_1$ and $R_2$ models.

For $R_{D_s^\ast}(q^2)$, all three leptoquark models shows an enhancement relative to the SM. The $S_1$ LQ model gives the largest value at high $q^2$, reaching approximately $0.64$, compared with the SM prediction of about $0.55$. The $R_2$ and $U_1$ models
also show an enhancement relative to the SM, with their
values remaining relatively close to each other.

These results suggest that the high-$q^2$ region may be
particularly useful for distinguishing the contributions
of the different leptoquark models.

\begin{figure}[!htbp]
\begin{tabular}{ccc}
\includegraphics[scale=0.40]{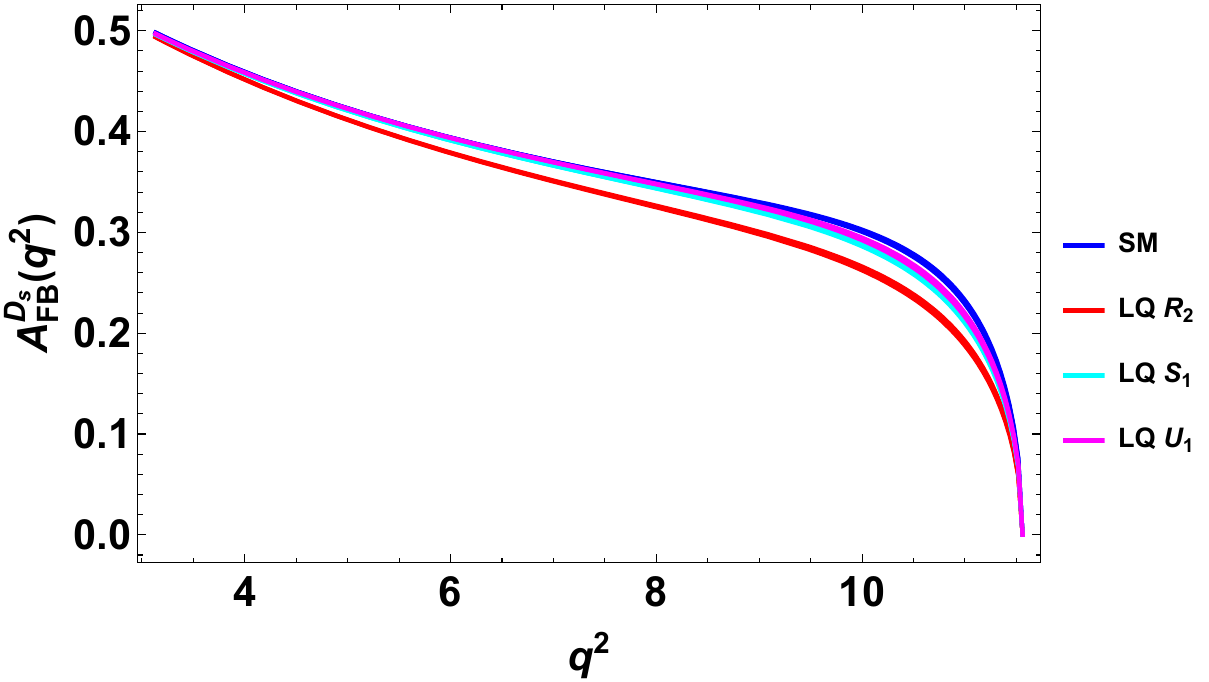}&
\includegraphics[scale=0.40]{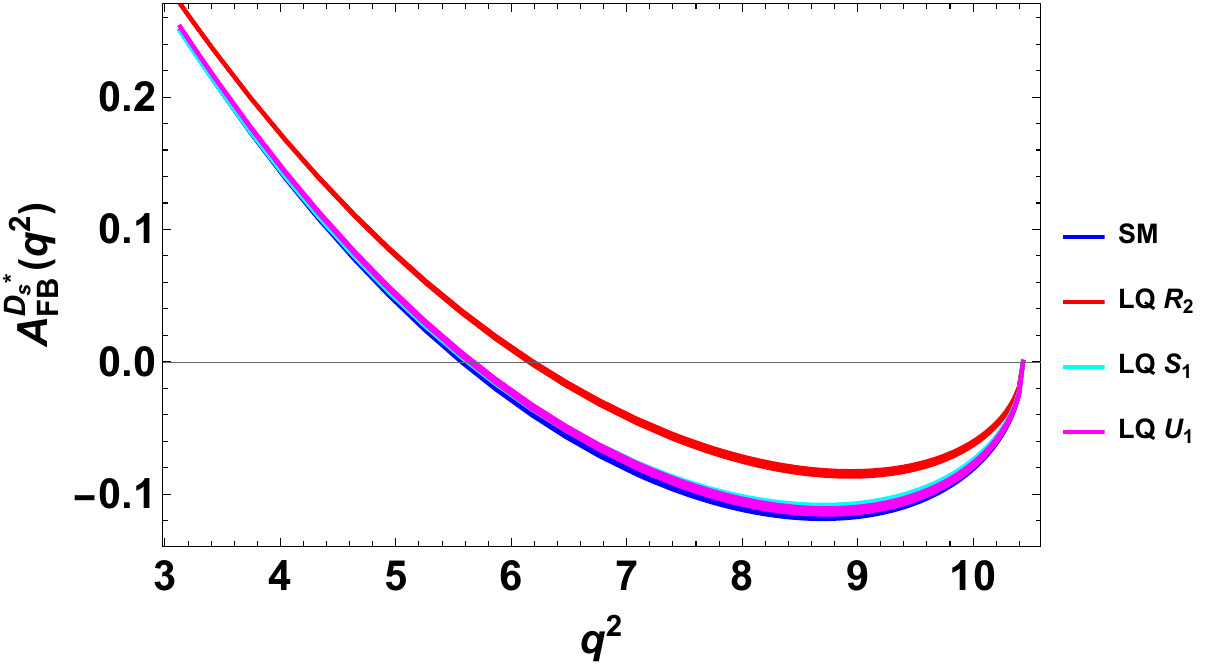}&
\end{tabular}
\caption{Predictions for the forward backward asymmetry  $A^{D_{s}}_{\text{FB}}(q^2)$ (left) and  $A^{D^{\ast}_{s}}_{\text{FB}}(q^2)$ (right) in the SM and in the Leptoquark Models of the type $R_{2},S_{1},S_{1}$ and $U_{1}$.}\label{fig:AFBLQ1}
\end{figure}

Figure.\ref{fig:AFBLQ1}  shows  the $q^2$ dependence of the forward-backward asymmetries $A^{\text{FB}}_{D_s}(q^2)$ and $A^{\text{FB}}_{D_s^\ast}(q^2)$ in the SM and the $R_2$, $S_1$, and $U_1$ leptoquark models.

For the $D_s$ final state meson , the forward-backward asymmetry decreases with increasing $q^2$ in  the LQ models under consideration. At low $q^2$ , all the three LQ models merges approximately at  $ A^{D_{s}}_{\text{FB}}=0.5$. The $R_2$ LQ model shows 
a downward deviation from the SM prediction, which becomes more prominent  at intermediate and high $q^2$. The values predicted by  $S_1$ and $U_1$ LQ models remains  close to that of the SM prediction.
All the predictions get a zero value of the forward backward asymmetry near the  high $q^{2}$ region.

For the $D_s^\ast$ final state meson, the $A^{D^{\ast}_{s}}_{\text{FB}}$ changes 
sign from positive to negative as $q^2$ increases. The
zero-crossing of $A^{D^{\ast}_{s}}_{\text{FB}}$ occurs  approximately at $q^2\simeq 5.5\,\mathrm{GeV}^2$ for the SM, $S_1$, and
$U_1$ LQ models, while the $R_2$ LQ model shows a shift
toward $q^2\simeq 6.2\,\mathrm{GeV}^2$.
The $R_2$ model also shows a less negative value  of  $A^{D^{\ast}_{s}}_{\text{FB}}$ approximately $-0.08$, compared with other LQ models whose values are around
$-0.11$ . These discrimination  suggest that the forward-backward asymmetry, particularly $A^{D^{\ast}_{s}}_{\text{FB}}$  may help distinguish the $R_2$ LQ model from the other leptoquark models.

\begin{figure}[!htbp]
\begin{tabular}{ccc}
\includegraphics[scale=0.40]{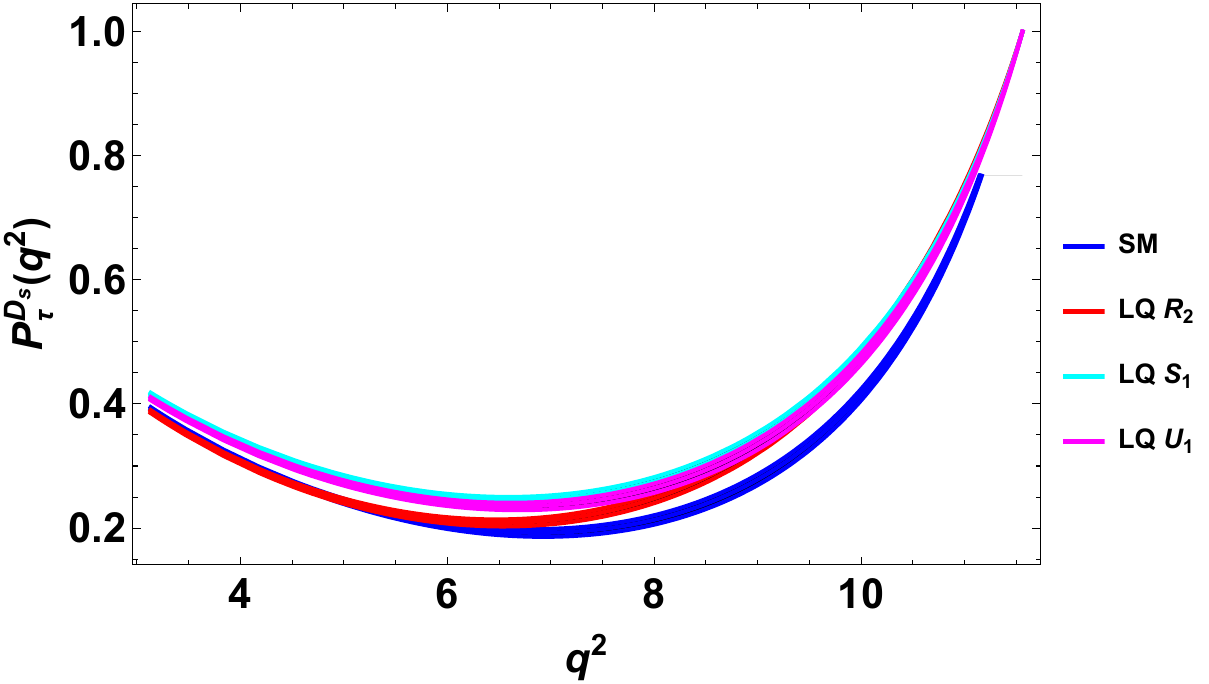}&
\includegraphics[scale=0.40]{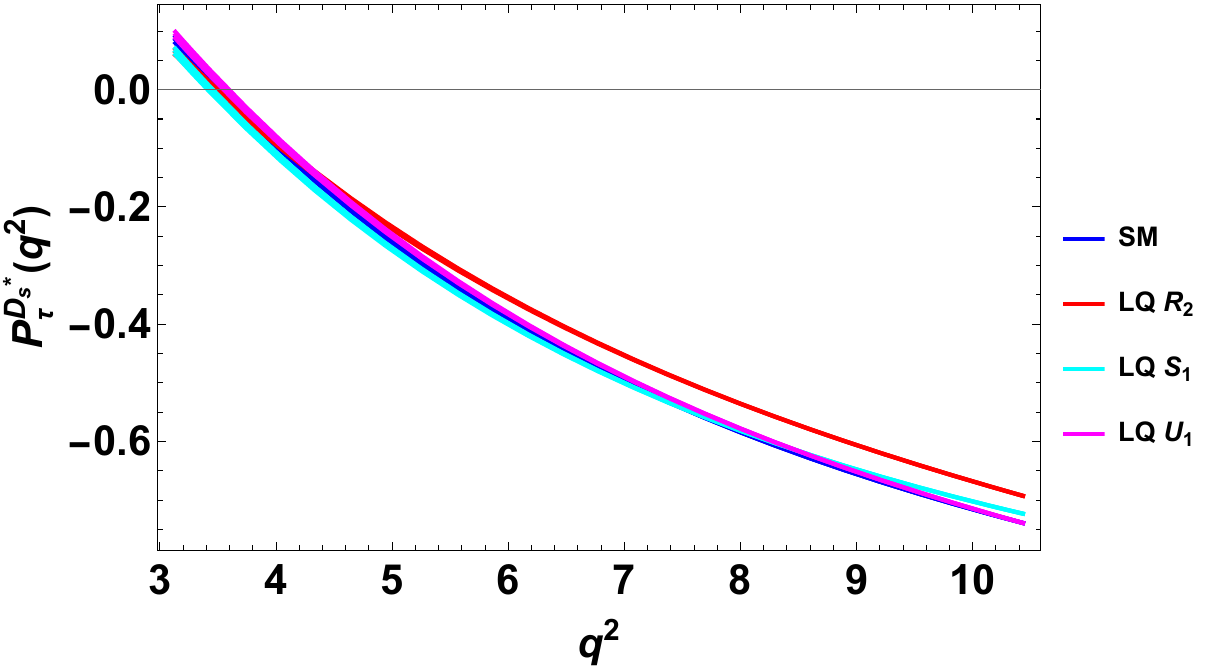}&
\end{tabular}
\caption{Predictions for the differential polarizations $P_\tau^{D_{s}^{(*)}}(q^2)$ in the SM  and in the Leptoquark Models of the type $R_{2},S_{1},S_{1}$ and $U_{1}$.}
\label{fig:LPADsLQ}
\end{figure}

Figure.\ref{fig:LPADsLQ}, represents  the $q^2$ dependence of the longitudinal $\tau$ polarization asymmetries $P_\tau(D_s;q^2)$ and $P_\tau(D_s^\ast;q^2)$ in the SM and the $R_2$, $S_1$,
and $U_1$ leptoquark models.

For the final state $D_{s}$, the polarization asymmetry $P_\tau(D_s)$ initially decreases with increasing $q^2$, reaching a minimum value around $q^2\simeq (6\text{--}7)\,\mathrm{GeV}^2$, and afterwards  increases towards the high $q^{2}$ values.
The $S_1$ and $U_1$ LQ models predict slightly larger polarization asymmetries compared to that of  SM at intermediate $q^2$ region, whereas the
$R_2$ model prediction stays relatively close to the SM.
The differences among the predictions become smaller near the maximum allowed $q^{2}$ values.

For the $D_s^\ast$ meson, the polarization asymmetry $P_\tau(D_s^*)$ decreases with increasing $q^2$ in all the LQ models under consideration. $P_\tau(D_s^*)$ changes its sign from positive to negative at low $q^2$ value. The $R_2$ LQ model shows a discrimination  compared to that of  SM at intermediate and high $q^2$.
Near $q^2\simeq 10\,\mathrm{GeV}^2$, the $R_2$ prediction is approximately $-0.68$, while the SM, $S_1$, and $U_1$ LQ models predictions overlap with each other and the value of $P_\tau(D_s^*)$ in these models are nearly $-0.72$. These deviations suggest that the $q^2$ dependence of $P_\tau(D_s^\ast;q^2)$ may help to distinguish the $R_2$
leptoquark model from the other LQ models under consideration.

\begin{figure}[!htbp]
\centering
\includegraphics[width=0.6\linewidth]{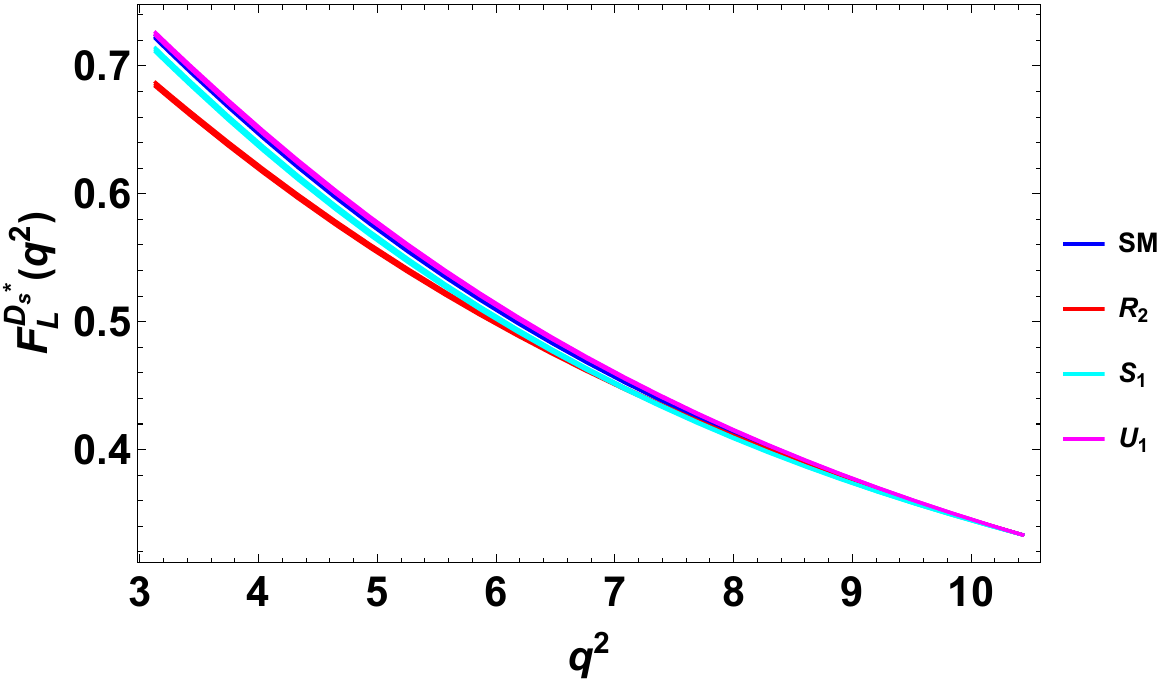}
\caption{Predictions for the longitudinal polarization fraction
$F_L^{D_s^\ast}(q^2)$ of the final-state $D_s^\ast$ meson
in the SM and in the Leptoquark Models of the type $R_{2},S_{1}$ and $U_{1}$.}
\label{fig:FDstLQ}
\end{figure}

Figure.\ref{fig:FDstLQ} demonstrates the $q^2$ dependence of the longitudinal polarization fraction $F_L^{D_s^\ast}(q^2)$ of the final-state
$D_s^\ast$ meson in the SM and the $R_2$, $S_1$, and $U_1$ leptoquark models. The polarization fraction  $F_L^{D_s^\ast}(q^2)$ decreases with
increasing $q^2$ in the LQ models under consideration.

At low $q^2$ values, the $U_1$ LQ model predicts a slightly larger value of $F_L^{D_s^\ast}(q^2)$ than the SM, reaching  $F_L^{D_s^\ast}(q^2)\simeq 0.72$ near $q^2\simeq 3\,\mathrm{GeV}^2$.
The prediction of $S_1$ LQ model remains relatively close to the SM value, whereas the $R_2$ model exhibits a deviation towards lower side with $F_L^{D_s^\ast}(q^2)\simeq 0.69$, in a similar region.

The differences among the predictions in the SM and in LQ models gradually decrease
with increasing $q^2$. All predictions converge to
approximately $0.33$ near the high $q^{2}$ region. Our predictions  suggest that the low-$q^2$ region
may be more sensitive to leptoquark particles, in particular those from the $R_2$ LQ model.
\begin{table*}[!htbp]\small%
\centering
\caption{Predictions for $R_{D_s}$, $R_{D_s^*}$, $P_\tau(D_s)$ and $P_\tau(D_s^*)$ in the leptoquark models. The first and second errors come from the hadronic form factors and the leptoquark couplings.}\label{tab:obserLQ1}
\begin{tabular}{ccccc}
\hline
\hline
LQ type & $R_{D_s}$& $R_{D_s^*}$   &$P_\tau(D_s)$ & $P_\tau(D_s^*)$ \\
\hline
$R_2$   &$0.300(10)(18)$ & $0.271(5)(9)$ & $0.295(24)(33)$
& $-0.473(8)(10)$      \\
$S_1$   &$0.339(12)(15)$ & $0.277(5)(8)$ &$0.319(24)(84)$ &$-0.516(7)(2)$ \\
$U_1$   &$0.344(12)(18)$ & $0.274(5)(10)$ &$0.309(24)(55)$ &$-0.508(8)(8)$ \\
\hline
\hline
\end{tabular}
\end{table*}
\begin{table*}[!htbp]\small%
\centering
\caption{Predictions for $F_L^{D_s^*}$, $\mathcal{A}^{\text{FB}}_{D_s}$ and $\mathcal{A}^{\text{FB}}_{D_s^{\ast}}$ in the leptoquark models. The first and second errors come from the form factors and the leptoquark couplings.}\label{tab:obserLQ2}
\begin{tabular}{cccc}
\hline
\hline
LQ type &$F_L^{D_s^*}$ &$\mathcal{A}^{\text{FB}}_{D_s}$& $\mathcal{A}^{\text{FB}}_{D_s^{\ast}}$\\
\hline
$R_2$   &$0.441(4)(1)$ & $0.338(3)(3)$ & $-0.030(4)(10)$ \\
$S_1$   &$0.442(4)(8)$ & $0.355(2)(14)$& $-0.059(4)(7)$\\
$U_1$    &$0.449(4)(3)$ & $0.359(2)(5)$& $-0.060(4)(5)$\\
\hline
\hline
\end{tabular}
\end{table*}
\begin{figure}[!htbp]
\begin{tabular}{ccc}
\includegraphics[scale=0.40]{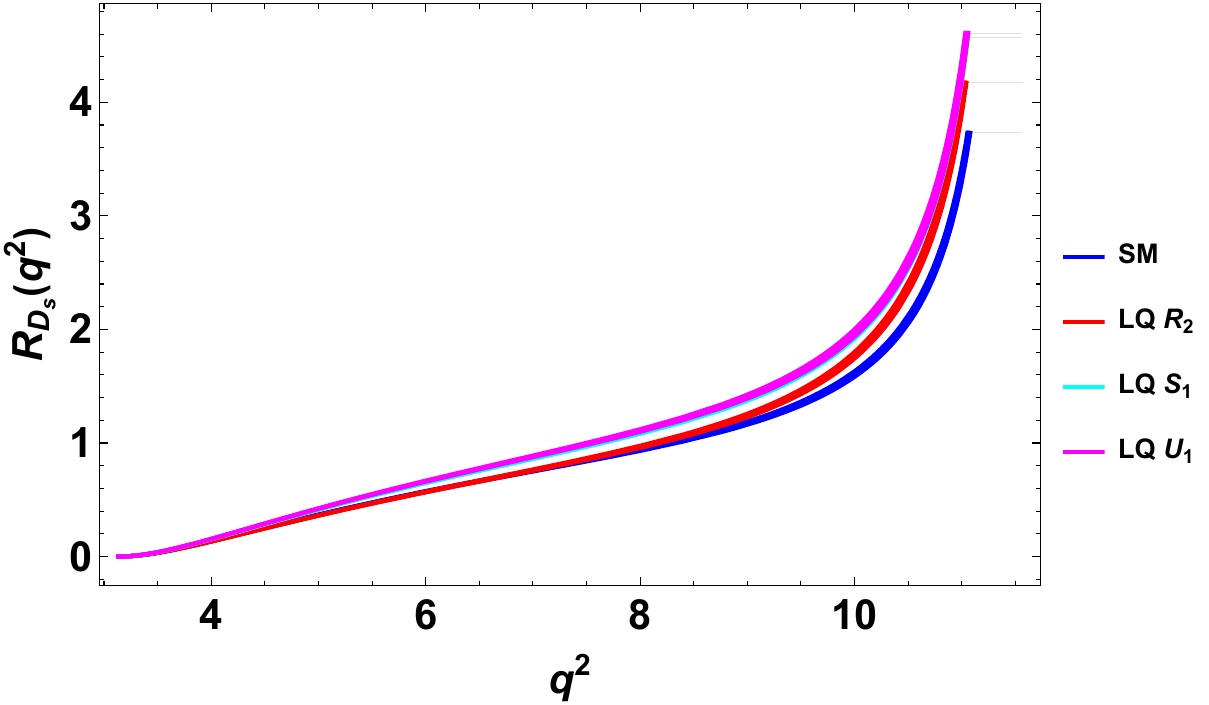}&
\includegraphics[scale=0.40]{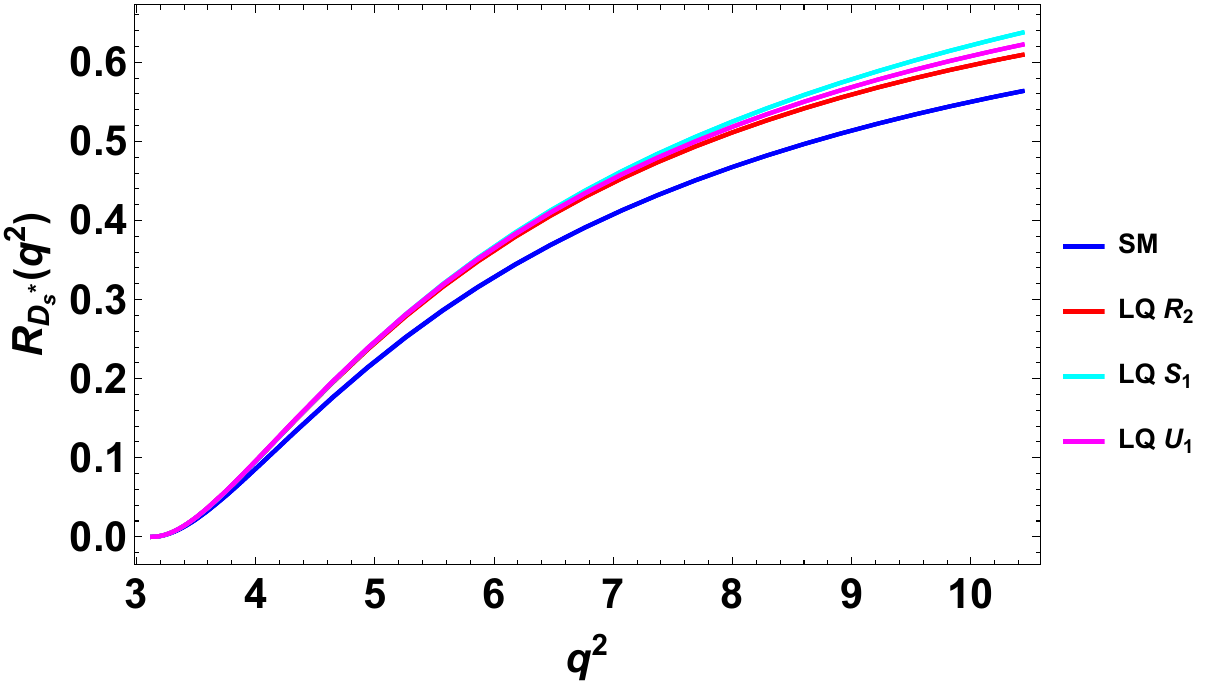}&
\end{tabular}
\caption{Predictions for the differential ratios $R_{D_{s}}(q^2)$ (left) and $R_{D^*_{s}}(q^2)$(right) in the SM and in the  Leptoquark Models of the type $R_{2},S_{1}$ and $U_{1}$.}
\label{fig:RDsLQ}
\end{figure}
\section{Conclusion}\label{Conc}
We have examined the constraints on the Wilson coefficients
in model-independent scenarios and in the $R_2$, $S_1$, and $U_1$ leptoquark (LQ) models through global fits to
$b\to c\tau\nu$ data. The fit includes measurements of
$R_{D^{(\ast)}}$, $P_\tau(D^\ast)$, $R_{J/\psi}$,
$F_L^{D^\ast}$, and $R_{\Lambda_c}$, accounting for
experimental uncertainties and correlations among the
measurements, as well as theoretical uncertainties and
correlations in the form-factor predictions.

For the model independent scenarios, $V_1$, $V_2$, and $S_2$, the global fit are compatible with data at $95\%$ CL. However, the scenario  $S_1$ is marginal, while the tensor scenario $T$ is excluded at 95\% CL. The three LQ models under  consideration, provides an  acceptable fits to the data, with pulls of approximately $4.5\sigma$.

Using the fitted parameters, we have computed the LFU ratios, longitudinal $\tau$ polarization asymmetries, longitudinal polarization fraction of the $D_s^\ast$ meson, and forward-backward asymmetries in $B_s\to D_s^{(\ast)}\ell\bar{\nu}_\ell$ decays. It has been observed that in the model-independent scenarios, the differential LFU ratios increases with $q^2$, with the $S_{1}$ and $S_{2}$ scenarios producing larger enhancements in $R_{D_s}(q^2)$ at high $q^2$ values.
The tensor scenario gives a comparatively larger enhancement in $R_{D_s^\ast}(q^2)$ at the  intermediate $q^2$ range. The NP contributions affect the forward-backward and $\tau$-polarization asymmetries differently across the different NP scenarios, leading to distinct $q^2$-dependent patterns, including shifts in the zero crossing of $A^{\rm FB}_{D_s^\ast}(q^2)$. The longitudinal polarization fraction $F_L^{D_s^\ast}(q^2)$ decreases with $q^2$ in all the NP scenarios and shows its largest separation among different scenarios at low $q^2$.

The LQ predictions demonstrates  similar trends, with differences among models that depend on both the observable and the $q^2$ region. In particular, the LQ predictions for $R_{D_s}(q^2)$ distinguished more clearly at high $q^2$, while the $R_2$ LQ model gives a distinct pattern in the forward-backward asymmetry and $\tau$ polarization of the $D_s^\ast$ final state. The predictions for $F_L^{D_s^\ast}(q^2)$ are most separated at low $q^2$ and become closer towards the SM at  the maximum value of kinematical region.

These results indicate  that measurements of the differential observables in $B_s\to D_s^{(\ast)}\tau\bar{\nu}_\tau$ decays can provide complementary information about the operator structure of possible new physics and help distinguish among different LQ models. The tensor predictions are included in the observable comparisons, although the corresponding single-operator scenario is
disfavored by the goodness-of-fit test.
\section*{Acknowledgements} 
This work is supported from the National Natural Science Foundation of China under Grant 12305104, 12665022, and the Education Department of Hunan Province under Grant No. 24B0503.
\bibliographystyle{refstyle}
\bibliography{references1}
\end{document}